\documentclass[12pt]{article}
\usepackage[margin=1in]{geometry}
\usepackage{latexsym}
\usepackage{graphicx}
\usepackage{amssymb}
\usepackage{amsmath} 
\usepackage{bm}
\usepackage{subcaption}
\usepackage{wrapfig}
\usepackage{url}
\usepackage{enumitem}
\usepackage{relsize}
\usepackage[pdftex,dvipsnames]{xcolor} 
\usepackage{natbib,hyperref}
\usepackage{longtable}
\usepackage{makecell}
\usepackage{multicol}
\usepackage{float}
\usepackage{lscape}
\usepackage[font=small,labelfont=bf]{caption}
\usepackage[final]{epsfig}
\usepackage{algorithm,algpseudocode}
\usepackage{xpatch}
\usepackage[normalem]{ulem}
\usepackage{xparse}
\usepackage{textcomp}
\usepackage{gensymb}
\usepackage{expl3}

\makeatletter
\newcommand{\bibColoredItems}[2]{%
  \@for\@tempa:=#2\do{%
    \expandafter\def\csname bib@colored@\@tempa\endcsname{#1}%
  }%
}

\newcommand\bib@setcolor[1]{%
  \ifcsname bib@colored@#1\endcsname
    \expandafter\color\expandafter{\csname bib@colored@#1\endcsname}
  \else
    \normalcolor
  \fi
}

\xpatchcmd\@bibitem
  {\item}
  {\bib@setcolor{#1}\item}
  {}{\PatchFailed}

\xpatchcmd\@lbibitem
  {\item}
  {\bib@setcolor{#2}\item}
  {}{\PatchFailed}

\makeatother
\bibColoredItems{blue}{birkhoff,truesdellnoll,coleman1974thermodynamics}

\definecolor{cyanblue}{HTML}{0086B3}

\hypersetup{
    colorlinks=true,
    citecolor=cyanblue,
    urlcolor=cyanblue,
    linkcolor=cyanblue
}

\begin{document}
\bibliographystyle{unsrt}

\begin{center}
{\LARGE \bf Exploding and jumping ceramics from the}

\vspace{4mm}
{\LARGE \bf perspective of wave propagation} \\

\vspace{5mm}

\normalsize
\vspace{2mm}
Ankit Kumar$^{1*}$, Justin Jetter$^2$, Eckhard Quandt$^2$ and Richard D. James$^1$

\vspace{2mm}
\vspace{2mm}
{\small $^1$Department of Aerospace Engineering and Mechanics,
University of Minnesota, Minneapolis, MN, USA } \\
{\small $^2$Institute for Materials Science, Faculty of Engineering,
Kiel University, Kiel, Germany}
\end{center}

\begingroup
\renewcommand{\thefootnote}{\fnsymbol{footnote}}
\footnotetext[1]{Corresponding author: kumar753@umn.edu}
\endgroup

\vspace{0.2in}
\normalsize
\vspace{0.2in}
\normalsize

\noindent {\normalsize {\bf Abstract:} } Thermally induced phase transformations in
crystalline materials can trigger dynamic instabilities, including sudden macroscopic jumps, structural fractures, or explosive failure. These events represent a coupled intersection of phase transformation kinetics, nonlinear elastodynamic wave propagation, and fracture mechanics.
In this study, we develop a one-dimensional wave propagation framework to investigate the intricate dynamics governing these coupled processes. Our primary focus is on recent observations of dramatic jumping and exploding in zirconia-based ceramic alloys during slow cooling through the martensitic phase transformation. By formulating and solving the corresponding Riemann problem, we analyze the critical roles of hysteresis and phase boundary kinetics in governing these dynamic phenomena.
The insights gained from our analytical model suggest that, with appropriate experimental validation, this model has the potential to predict key characteristics such as the fracture initiation point and, in cases when the specimen suddenly jumps, the magnitude of the jump. This predictive framework is crucial for designing and optimizing experimental setups that harness abrupt actuation characteristics. These advancements offer a theoretical foundation for utilizing shape memory ceramic alloys in novel, high-speed applications such as one-time micro-actuation and rapid sensing, where controlled dynamic fracture is a desirable mechanism.
\\
\vspace{3mm}
\normalsize


\vspace{5mm}

\section{Introduction}
Shape memory alloys (SMAs) are widely used in  medical applications and to a lesser extent in aerospace, instrumentation, and battery thermal management applications because of their remarkable pseudoelasticity and shape recovery \cite{mohd_jani_review_2014}. These functionalities arise from stress and temperature-induced, reversible phase transformations between martensite and austenite. Over the past few decades, significant progress has been made in developing constitutive models and prototypes to harness the thermomechanical properties of SMAs.

Temperature-induced first-order phase transformations are broadly classified into two types: thermoelastic and adiabatic \cite{harikrishnan_characteristic_2009}. Thermoelastic transformations are characterized by the gradual growth or shrinkage of specific martensite domains as the temperature is systematically decreased or increased, with the transformation rate being influenced by the rate of temperature change. In contrast, adiabatic transformations involve rapid phase transformation, often referred to as the ``burst" transformation, first documented by Machlin and Cohen \cite{machlin_burst_1951} in Fe-Ni alloys, where the martensite transformation was perceptible as an audible click. Thus, the burst transformation is accompanied by the generation of stress waves within the material. 

Wave mechanics has been used to understand the kinetics
of the martensitic transformation and its influence on the phase boundary speed. To model the kinetics of phase transformation, a sharp interface model \cite{abeyaratne_driving_1990,james_propagation_1980,abeyaratne_dynamics_1994,abeyaratne_dynamics_1994-1,abeyaratne_kinetic_1991} has been widely studied. In this approach, a moving phase boundary between the austenitic and martensitic phases is treated as an interface of discontinuity of the strain and temperature, kinematically similar to a shock wave,  but typically having a much larger discontinuity of strain and also a release of latent heat at the moving phase boundary. The balance laws of mechanics and constitutive relations are applied to derive the jump condition of strain and velocity across the phase boundary. However, these conditions alone are insufficient to uniquely determine the phase boundary speed in the subsonic regime.  

A lack of uniqueness is also well-known in the study of ordinary shock waves.  In the typical case, e.g., Riemann problems\footnote{The initial conditions are a piecewise constant strain and velocity.}, there are two solutions that satisfy all relevant boundary and initial conditions.  Almost any reasonable physical criterion -- addition of a vanishingly small viscosity \cite{hopf_viscosity}, the inclusion of thermodynamics, criteria based on whether acoustic waves ``catch up to'' or ``bleed off from'' the shock \cite{lax1973hyperbolic} -- eliminates the unphysical shock, restoring uniqueness in typical cases. 

With phase boundaries modeled by a multi-well free
energy as a function of strain and temperature, typical Riemann problems have infinitely many
solutions \cite{james_propagation_1980}, so an additional kinetic relation
is required to ensure uniqueness.  Abeyaratne and Knowles \cite{abeyaratne_driving_1990} proposed such a kinetic relation between the normal velocity of the phase boundary and the local driving traction acting across it to determine the phase boundary speed. Several experiments have been conducted to establish kinetic relations that govern impact-induced phase transformations in shape memory alloy systems such as NiTi \cite{escobar_stress-wave-induced_2000,niemczura_dynamics_2006} and Cu–Al–Ni \cite{escobar_pressure-shear_1993,abeyaratne_kinetics_1997}.
An issue with such experiments conducted so far is the limitation of few data points or quite large scatter in the plots of phase boundary velocity vs.~driving force. Therefore, a better understanding of the kinetics of phase transformation is needed.  

Unexpected dynamic behavior during phase transformation was observed in the ceramic shape memory material (Zr/Hf)O$_2$(YNb)O$_4$ \cite{gu_exploding_2021}. This ceramic undergoes a tetragonal-to-monoclinic phase transformation upon cooling, resulting in sudden jumps or even explosive disintegration. At other compositions (with the
same elements), phase transformation leads to a slow and steady fragmentation at the grain boundaries, a phenomenon termed `weeping'; on slow cooling through the phase transformation, the sample  decomposes into a pile of powder consisting mainly of single crystal grains.

Dynamic jumps caused by phase transformation have also been observed in  Cu-Al-Ni \cite{guzilova_burst-like_2020,nikolaev_burst_2014,nikolaev_jumping_2021,kustov_crossover_2023}, Cu-Al-Fe-Mn \cite{yang_jumping_2016} and  Ni-Fe-Ga-Co \cite{nikolaev_burst_2010,nikolaev_burst-like_2020,nikolaev_influence_2016,malygin2019}. In these alloys, the sample first undergoes a stress-induced martensitic transformation resulting in a detwinned martensite state after unloading. Upon subsequent heating, a temperature-induced martensite-to-austenite phase transformation occurs, leading to a sudden transformation and dynamic jump motion of the sample. Similar phenomena involving jumping and fracture have also been observed in organic crystals, which are attributed to abrupt 
phase transformations \cite{yadava_extraordinary_2020,tong_photomechanical_2020,naumov_mechanically_2015}. Another example of jumping was seen in Co-Ni-Ga (near the Heusler composition), where the sample undergoes a martensitic transformation upon cooling and shows jumping upon heating (Private communication: Prof. Ing. Hanus Seiner, Czech Academy of Sciences). 

These phenomena are linked to the burst transformation. To our knowledge, the ceramic (Zr/Hf)O$_2$(YNb)O$_4$ is the first shape memory material to show jumping and exploding upon cooling during the temperature-induced transformation of austenite to martensite, unlike Cu-Al-Fe-Mn, Ni-Fe-Ga-Co, Cu-Al-Ni and Co-Ni-Ga where the transformation is from martensite to austenite upon heating.

This paper aims to elucidate the phenomenon of jumping and explosive phenomena during phase transformation in the context of (Zr/Hf)O$_2$(YNb)O$_4$ ceramic material, using a one-dimensional wave propagation analysis based on the sharp interface model with the kinetic relation of Abeyaratne and Knowles \cite{abeyaratne_driving_1990}. 
 This proposed framework effectively captures the jumping and exploding behavior of the ceramic sample. Section 2 summarizes the experimental findings by Gu et al.\cite{gu_exploding_2021}, while the subsequent sections develop the wave mechanics associated with the burst transformation to explain the exploding and jumping of the sample during phase transformation.

\section{Exploding, jumping and weeping in zirconia-based oxide systems}

The alloy ((Zr$_\psi$ Hf$_{1-\psi}$)O$_2$) $_{0.775}$ ((Y$_{0.5}$Nb$_{0.5})$O$_2$) $_{0.225}$ exhibits a first-order martensitic phase transformation upon cooling
across a broad compositional range of the Zr/Hf ratio ($\psi$). It transforms from a tetragonal (austenite) to a monoclinic (martensite) structure on cooling. The resulting martensite lattice  comprises three different sets of monoclinic variants 
arising from three distinct correspondences, labeled as 1a, 1b, and 2. These correspondences describe which atoms go where upon transformation.  The stretch tensors of variants 1a and 1b share the same middle eigenvalue, but are not symmetry related, while the stretch tensor for variant 2 has distinct eigenvalues \cite{gu_exploding_2021}
from that of the other correspondences.
The thermal hysteresis associated with the temperature-induced phase transformation is expressed as $\frac{1}{2}(A_s + A_f - M_f - M_s)$, where $A_s$ and $A_f$ denote the austenite start and finish temperature, respectively, and $M_s$ and $M_f$  are the martensite start and finish temperature.   

In a number of alloy systems, 
reversibility has been linked to the satisfaction of
conditions of compatibility, i.e., conditions under which the phases fit together perfectly at an interface (``$\lambda_2 = 1$'',
\cite{zarnetta_identification_2010,ni_exceptional_2016,cui_combinatorial_2006}), or fit together perfectly in many different ways  without stressed transition
layers ($\lambda_2 = 1$ plus additional conditions of supercompatibility \cite{Gu2018, chluba_ultralow-fatigue_2015}).
Here, $\lambda_2$ is the middle eigenvalue of the stretch tensor,
i.e., the positive-definite, symmetric tensor that maps appropriately chosen lattice vectors of the parent phase to
those of the transformed phase. By tuning the lattice parameters to meet these supercompatibility criteria, dramatic reductions in hysteresis and significant improvements in cyclic reversibility have been achieved \cite{zarnetta_identification_2010}.

\begin{figure}[h]
  \centering
  \begin{subfigure}[b]{0.4\textwidth}
    \includegraphics[width=\linewidth]{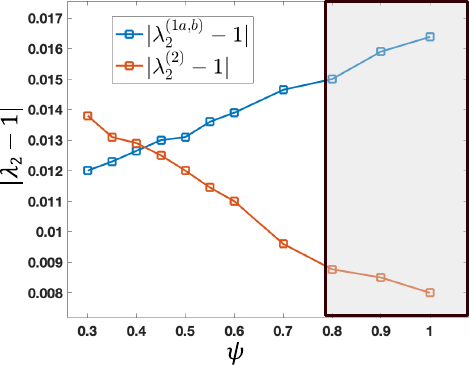}
    \caption{}
    \label{fig:hysteresis_a}
  \end{subfigure}
  \hspace{3em}
  \begin{subfigure}[b]{0.382\textwidth}
    \includegraphics[width=\linewidth]{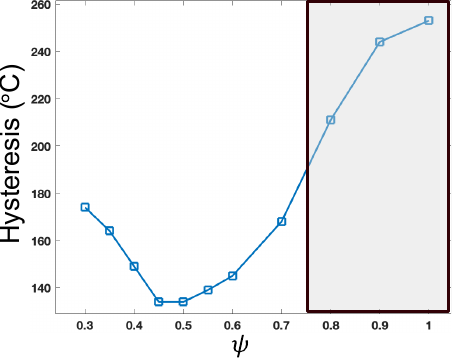}
    \caption{}
    \label{fig:hysteresis_b}
  \end{subfigure}\\
  \caption{Dependence of martensitic transformation characteristics on Zr content ($\psi$) in the ((Zr$_\psi$ Hf$_{1-\psi}$)O$_2$)$_{0.775}$((Y$_{0.5}$Nb$_{0.5})$O$_2$)$_{0.225}$ system \cite{gu_exploding_2021}. (\protect\subref{fig:hysteresis_a}) The kinematic compatibility parameter $|\lambda_2-1|$ for correspondences 1 and 2, (\protect\subref{fig:hysteresis_b}) thermal hysteresis of sample with varying zirconia composition ($\psi$). The shaded region shows the composition range where Correspondence 2 was favored based on conditions of compatibility (satisfying $\lambda_2 \approx 1$), while jumping, weeping and exploding behaviors were observed.}
\end{figure}

Gu et al. \cite{gu_exploding_2021} measured lattice parameters and thermal hysteresis across various compositions of ((Zr$_\psi$ Hf$_{1-\psi}$)O$_2$)$_{0.775}$((Y$_{0.5}$Nb$_{0.5})$O$_2$)$_{0.225}$ to obtain the stretch tensors for Correspondences 1(a,b) and 2. For Correspondence 1(a,b), varying the Zr/Hf ratio ($\psi$) did not lead to
supercompatibility. However, for Correspondence 2, increasing the Zr/Hf ratio within the range of 0.8 - 1.0, resulted in an approximate satisfaction of $
\lambda_2 = 1$ (Figure \ref{fig:hysteresis_a}). Despite this, hysteresis increased with an increasing Zr/Hf ratio in the same range (Figure \ref{fig:hysteresis_b}). Also, contrary to the expected improvement in reversibility, this resulted in jumping, exploding, or weeping behavior at the highest Zr/Hf ratio when cooling through the martensitic phase transformation\footnote{Jumping and exploding motion are generally classified as burst transformations due to sudden dynamic motion.}. Gu et al.~\cite{Gu2018} attributed this phenomenon to an unusual feature of Correspondence 2 in this particular system: although this correspondence has 4 variants of the
monoclinic phase, arbitrary compatible microstructures made with these 4 variants necessarily can only produce a plane strain, although these microstructures can be quite complex. This implies very poor compatibility of the Correspondence 2 at grain boundaries
for most relative orientations of the grains.  

\textit{A priori}  nucleation of the new phase during temperature-induced phase transformation can occur on the bottom surface of the sample in contact with the cooling plate or on its top surface exposed to ambient air. The latter may result from convective cooling dominating over conduction, while nucleation at the bottom surface could occur under conduction-dominated cooling. This competition depends on the imposed cooling rate of the cooling plate. Also, convective and radiative heat transfer in air dominates at high transformation temperatures, whereas conductive heat transfer becomes dominant at lower transformation temperatures (see \hyperref[heat_analysis]{Appendix~\ref*{heat_analysis}}). Identifying whether nucleation occurs at the top or bottom surface remains challenging, since convective cooling depends on the geometry of the surface; in addition, the hottest part of the interface with the plate is likely to be hidden. In this paper, we give a wave propagation analysis for both of these scenarios.

\section{One-dimensional model for phase transformation}
\begin{figure}[h]
  \centering
  \begin{subfigure}[b]{0.38\textwidth}
    \includegraphics[width=\linewidth]{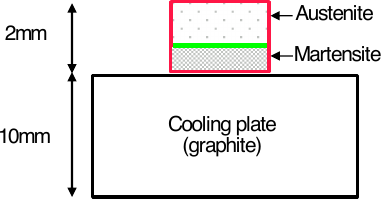}
    \caption{}
    \label{fig:expsetup_a}
  \end{subfigure}
  \hspace{3em}
  \begin{subfigure}[b]{0.38\textwidth}
    \includegraphics[width=\linewidth]{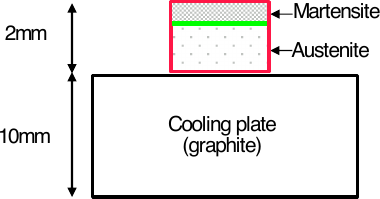}
    \caption{}
    \label{fig:expsetup_b}
  \end{subfigure}\\
  \caption{Schematic of the one-dimensional experimental setup for temperature-induced phase transformation.
(\protect\subref{fig:expsetup_a}) Nucleation initiates at the bottom surface, driven by conductive cooling.
(\protect\subref{fig:expsetup_b}) Nucleation initiates at the top surface, driven by convective cooling.
The green line denotes the propagating phase boundary. Ordinary shock and acoustic waves are not shown.}
  
  \label{abc}
\end{figure}

We introduce a simple one-dimensional model for a ceramic alloy sample undergoing phase transformation. A cylindrical 2 mm long sample, initially in the austenitic (tetragonal) phase at high temperature, is cooled by placing it on a 10 mm thick graphite plate maintained at a cooling rate of 10 K/min. When the temperature reaches the transition point, the austenite phase transforms into the martensitic (monoclinic) phase, the propagating phase boundary separating these regions is schematically illustrated in Figure \ref{abc}. Table \ref{table} presents the material properties. The exact material properties of the specific alloy are not known; therefore, the material properties of zirconia in its austenitic and martensitic phases \cite{zhao_elastic_2011} have been used for the analysis. The martensitic phase has a higher acoustic impedance compared to the austenite phase, whereas the graphite plate has the lowest impedance.

\begin{table}[h!]
\centering
\begin{tabular}{ |c|c|c|c|c|c| } 
 \hline
 Material & Elastic modulus (GPa) & Density (kg/m$^3$) & Wave speed (m/s) & Impedance (Z) \\
 \hline
 Graphite plate & 5.19 & 1720 & 1738.33 ($c_p$) & 2.989 \\ 
 \hline
 Austenite & 212 & 6100 & 5895 \ \ \ \ ($c_1$) & 35.95 \\ 
 \hline
 Martensite & 241 & 5830 & 6429 \ \ \ \ ($c_2$) & 37.48 \\ 
 \hline
\end{tabular}
\caption{Material properties of cooling plate (graphite) and zirconia austenite and martensite phase.}
\label{table}
\end{table}

\section{Constitutive relation}

\begin{figure}[h!]
  \centering
  \begin{subfigure}[b]{0.47\textwidth}
    \includegraphics[width=\linewidth]{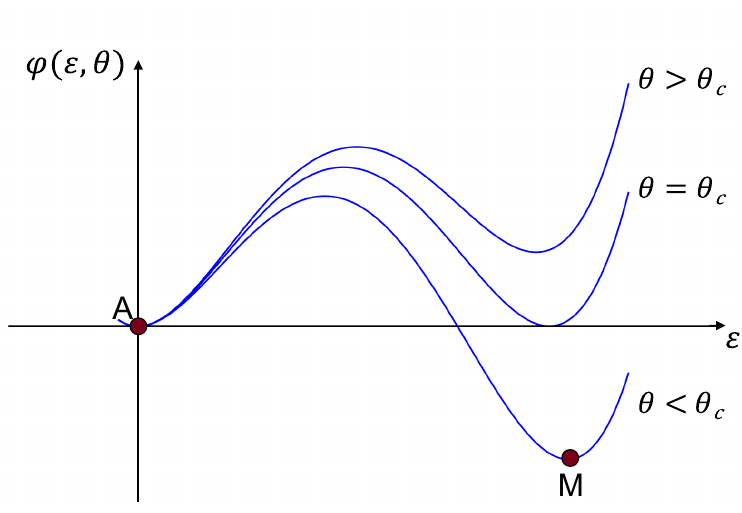}
    \caption{}
    \label{fig:free_energycurve1}
  \end{subfigure}
\hspace{3em}
  \begin{subfigure}[b]{0.37\textwidth}
    \includegraphics[width=\linewidth]{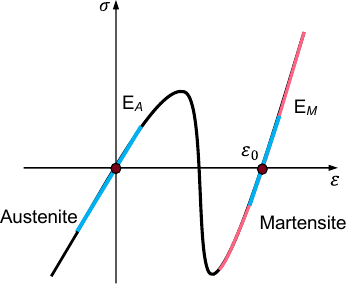}
    \caption{}
    \label{fig:stress strain curve}
  \end{subfigure}\\
  \caption{Constitutive relations for the phase-transforming material.
(\protect\subref{fig:free_energycurve1}) Free energy density $\varphi(\varepsilon, \theta)$ versus strain, illustrating a double-well potential with equivalent energetic minima at the critical temperature $\theta_c$.
(\protect\subref{fig:stress strain curve}) The corresponding stress-strain response, where $E_A$ and $E_M$ denote the elastic moduli of the austenite and martensite phases, respectively.}

\end{figure}

Figure \ref{fig:free_energycurve1} illustrates a one-dimensional free energy curve $\varphi(\varepsilon,\theta$) as a function of strain at varying temperature, where `$\theta_c$' is the critical temperature at which both energy minima are at the same level. Lowering the temperature below the critical value results in a new stable minimum in the energy landscape favoring transformation to a new phase. `A' and `M' represent the phases of austenite and martensite under zero stress conditions. Figure \ref{fig:stress strain curve} shows the stress-strain relationship corresponding to the free energy curve, showing a linear relationship near zero stress conditions relevant to the linear elastic nature of the ceramic material. `E$_A$' and `E$_M$' denote the elastic moduli for the austenite and martensite phases, respectively. Furthermore, `$\varepsilon_0$' represents the strain that occurs during the phase transformation from austenite to martensite. The phase transformation strain is dependent on the orientation of the austenite crystal structure. The zirconia sample shows a high phase transformation strain in the range of 3-7\% \cite{lai_shape_2013}, but for the one-dimensional case, the phase transformation strain ($\varepsilon_0$) of 4\% is assumed for analysis.

For the cases of dynamic jumps observed in Cu-Al-Fe-Mn, Ni-Fe-Ga-Co, and Cu-Al-Ni \cite{guzilova_burst-like_2020,nikolaev_burst_2014,nikolaev_jumping_2021,kustov_crossover_2023, yang_jumping_2016, nikolaev_burst_2010,nikolaev_burst-like_2020,nikolaev_influence_2016,malygin2019},
the sample is prepared to be in a detwinned martensite state via pre-straining. Prior to the onset of the reverse transformation upon heating,  the mechanically detwinned martensite must undergo re-twinning to achieve the specific volume fraction required for compatible austenite/martensite interfaces. This structural constraint imposes a substantial energy barrier. Consequently, significant overheating above the nominal transformation temperature is required to trigger the reverse transformation \cite{picornell_stabilisation_2001,picornell_burst-like_2020}. 

Evidently, the mechanism for abrupt transformation in ((Zr$_\psi$ Hf$_{1-\psi}$)O$_2$)$_{0.775}$((Y$_{0.5}$Nb$_{0.5})$O$_2$)$_{0.225}$ is quite different.  In that case  $\lambda_2 \approx 1$ has been tuned to satisfy the supercompatibility condition,  favoring the formation Correspondence 2 of the martensitic phase \cite{gu_exploding_2021}. However, while Correspondence 2 
can form a large variety of complex microstructures in
the pure martensitic phase, it is kinematically constrained to produce plane strain. This results in severe incompatibility at all but a few specific grain boundary orientations. We theorize that this feature imposes a substantial energy barrier to nucleation and growth. This large energy barrier between different phases acts as a hindrance to reversible phase transformation and results in high thermal hysteresis and a burst-type transformation. 

\subsection{Jump in free energy}\label{free_energy}

A first-order phase transformation is accompanied by a jump in the free energy. For the simplest one-dimensional model \cite{ericksen1975equilibrium} under dead loading, the uniaxial stress is $\sigma = \partial \varphi/\partial \epsilon$,
where $\varphi (\varepsilon, \theta)$ is the free energy as a function of uniaxial strain and temperature. The temperature dependent Maxwell stress $\sigma = \sigma_M(\theta)$ represents the stress at which the two phases are both minimizers of the total energy (specimen + loading device energies) and therefore have the same total free energy:
\begin{equation}\label{maxwell_stress}
\varphi(\varepsilon_\beta, \theta)- \sigma_M \varepsilon_\beta = \varphi(\varepsilon_\alpha, \theta)  - \sigma_M \varepsilon_\alpha.
\end{equation}
A phase transformation at Maxwell stress $\sigma_M$ during loading or unloading is interpretable as dissipation-free, i.e., zero hysteresis under quasistatic conditions.

\begin{figure}[h!]
  \centering
   \includegraphics[width=0.55\linewidth]{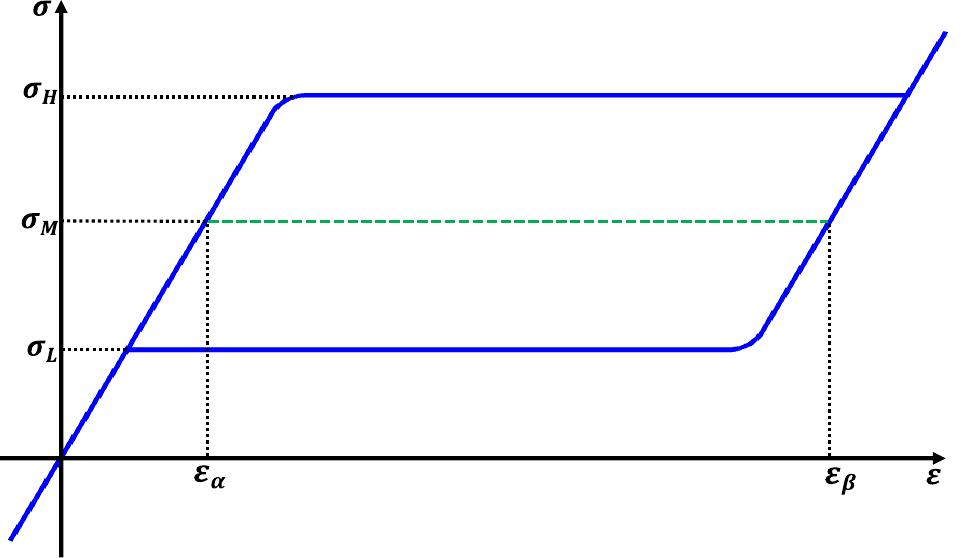}
     \caption{Stress-strain hysteresis loop characteristic of the stress-induced phase transformation.}
    \label{fig:str_strain_a}
 \end{figure}

The jump in free energy can be estimated from the experimental stress-strain curve of the stress-induced zirconia transformation. Figure \ref{fig:str_strain_a} illustrates a hysteresis loop for the reversible stress induced phase transformation. Since all transformations are dissipative to some extent, the Maxwell stress cannot be measured directly, but is commonly approximated as the average of the forward $\sigma_H$ and reverse $\sigma_L$ transformation stresses.
Lai et al.~\cite{lai_shape_2013} present a stress-strain hysteresis curve for 10 cycles of zirconia phase transformation (16 mole\% CeO$_2$-ZrO$_2$) under compression. Using data from the first cycle of the stress-strain hysteresis curve and applying the equation \ref{maxwell_stress}, the jump in free energy is estimated to be 11 MPa.

Although our sample is of a different composition, this value provides a conservative reference of the jump in free energy; we used this value to guide the wave propagation analysis below. Our sample exhibiting jumping/exploding phenomena has a large energy barrier due to the plane strain condition described above, and is expected to transform at a free energy difference higher than the above reference value.
      
\section{Wave dynamics in \texorpdfstring{\boldmath$x-t$}{x-t} space}

The burst transformation generates stress waves. We use a Lagrangian description of the motion, $y(x,t), \ 0 \le x \le L, \ t>0$, and we follow standard practice of representing the motion in $x-t$ diagram. We assume that the stress-strain response can be approximated as linear for stresses near zero in each phase by itself, consistent with the linear elastic nature of the ceramic material. Consequently, all rarefaction fans that would occur for nonlinear stress-strain curves degenerate to weak shocks. Both shocks and phase boundaries are modeled as singular surfaces involving jump discontinuities in strain and velocity. If the strains on each side of a discontinuity belong to the same phase, we classify the discontinuity as a shock wave; if they belong to different phases, we classify it as a phase boundary.

\begin{figure}[h!]
\centering
 \includegraphics[width=\linewidth]{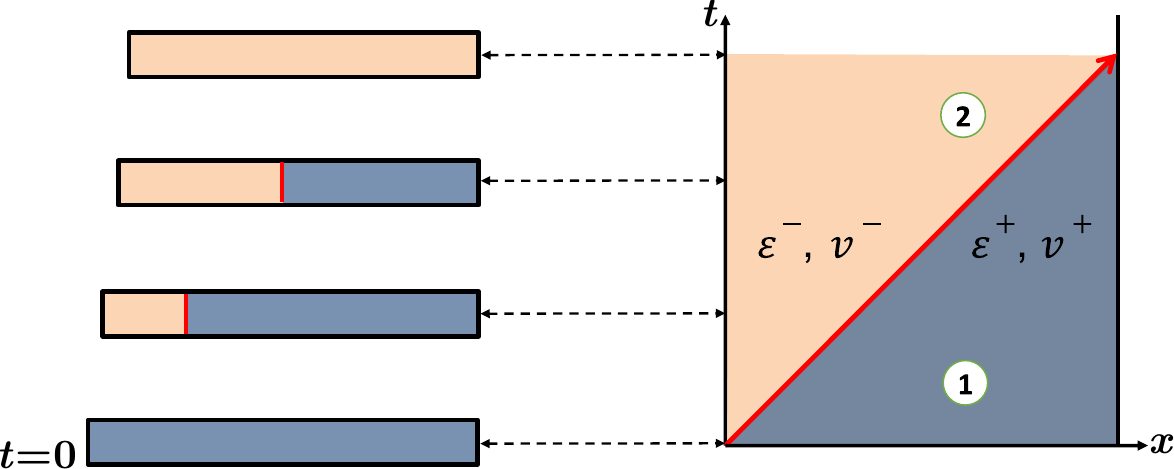}
\caption{$x-t$ diagram (right) illustrating the propagation of a discontinuity. The red arrow denotes the discontinuity (shock wave or phase boundary). The corresponding Eulerian representation is shown on the left. Region 2 ($\varepsilon^-, v^-$) represents the state behind the discontinuity, while Region 1 ($\varepsilon^+, v^+$) represents the state ahead of it.}
    \label{x-t1}
\end{figure}

Figure \ref{x-t1} presents the $x-t$ diagram showing a shock, where the discontinuity (phase boundary or shock wave) is represented by a straight line (red arrow) with a slope equal to the inverse of the Lagrangian speed of the discontinuity. As the discontinuity propagates to the right, the region to the left undergoes a change in length determined by the strain jump across the discontinuity.

Let $(\varepsilon^+, v^+)$ and $(\varepsilon^-, v^-)$ denote the strain and velocity in region 1 (ahead) and region 2 (behind), respectively. Let $\rho_0$ denote the density (mass per unit length) in the reference configuration (at $t=0$) and `$s$' be the Lagrangian speed of the discontinuity. We define the jump in any quantity $f$ across the discontinuity as $[\![f]\!] = f^+ - f^-$. We use standard notation:  the superscripts ($+$) represent the region on the right  and ($-$) represent the region on the left of a shock, regardless of whether the shock is moving forward or backward.

A necessary and sufficient condition that a deformation $y(x,t)$ is continuous across a discontinuity of strain and velocity is that the kinematic compatibility condition (Hadamard jump condition) is satisfied at shocks and phase boundaries:
\begin{equation}\label{jump1}
   s [\![\varepsilon]\!] + [\![v]\!] = 0 \quad \implies \quad s(\varepsilon^+ - \varepsilon^-) + (v^+ - v^-) = 0
\end{equation}
The one-dimensional wave propagation equation appropriate to this situation is 
\begin{equation*}
    \rho_o \ddot{y}=   \sigma'(\varepsilon) y_{xx},
\end{equation*}
where $\varepsilon = y_x-1$, prime denotes $\partial/\partial \varepsilon$ and superposed dot denotes $\partial/\partial t$.
Integration of the wave equation  across the discontinuity and the use of (\ref{jump1}) yields the Rankine-Hugoniot jump condition:
\begin{equation}\label{jump2}
 \rho_0 s^2 = \frac{[\![\sigma]\!]}{[\![\varepsilon]\!]} = \frac{\sigma^+ - \sigma^-}{\varepsilon^+ - \varepsilon^-}
\end{equation}
The condition (\ref{jump1}, \ref{jump2}) applied at all shocks and phase boundaries are necessary and sufficient for the existence of a continuous motion $y(x,t)$ with the indicated strains and velocities. 
(For sufficiency, the constants of integration in regions between shocks have to be chosen
appropriately.)  An exception to
this rule is at the interface between two (unglued) bars. Such an interface cannot support tension, so, if this situation occurs
at $t  = t_0 >0$ and the continued analysis of the jump conditions reveals a tensile stress at the interface, then this solution must
be discarded and replaced by a solution satisfying a zero stress boundary condition for $t  > t_0$ in both bars at the interface. In this case, a gap  opens up between the bars, similar to spalling.

Given  continuous initial conditions $(y(x,0), \dot{y}(x,0))$$, -\infty < x < \infty$, with piecewise constant strain and velocity, solutions can generally be constructed using the methods described
above. But, in the case of a non-monotone stress-strain curve, solutions with shocks separating two different phases may not be unique \cite{james_propagation_1980, Abeyaratne_Knowles_2006}, due to the absence of a kinetic relation. Below,
we adopt a specific kinetic relation due to Abeyaratne and Knowles.

Throughout this paper, we distinguish shock waves in the $x-t$ diagram  using a color code: compressive shocks and regions are represented in blue, while tensile shocks and regions are represented in red and phase boundary in green color.

{\color{blue} }

\section{\texorpdfstring{\boldmath$x-t$}{x-t} diagram}

It is not clear from experimental observations whether the
nucleation of the martensite on (slow) cooling occurs at the
top or bottom of the specimen.  This issue is discussed in more
detail in \hyperref[heat_analysis]{Appendix~\ref*{heat_analysis}}.  Because of this uncertainty, we consider
both possibilities here.

\subsection{Nucleation at the bottom surface}
\begin{figure}[h!]
\centering
 \includegraphics[width=\linewidth]{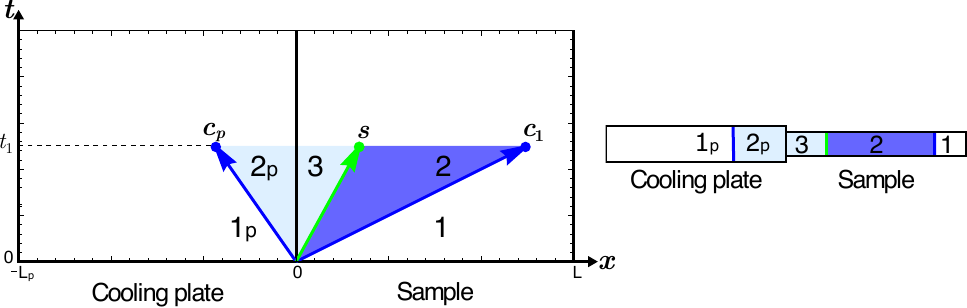}
 \caption{$x-t$ diagram showing martensite nucleation at the interface with the cooling plate;  the right image is the corresponding Eulerian depiction at time `$t_1$'.  The wave speed in austenite, cooling plate and phase boundary speed are `$c_1$', `$c_p$' and `$s$', respectively.}
    \label{cond1}
\end{figure}

In this configuration, martensitic nucleation initiates at the bottom surface ($x=0$), where the sample is in contact with the cooling plate. The transformation is driven by conduction-dominated cooling, with the phase boundary propagating upward from the bottom surface.
Figure \ref{cond1} shows the $x-t$ diagram. Upon initiation, the compressive wave travels towards the top surface of the sample with elastic wave speed ($c_1$). The phase boundary propagates at speed `$s$' (green line), trailing behind the compressive wave. Simultaneously, a compressive wave travels in the cooling plate with the elastic wave speed of the cooling plate ($c_p$).

\begin{itemize}
    \item {Region 1 (Sample):} Stress-free austenite ahead of the wave.
    \item {Region 2 (Sample):} Compressed austenite between elastic wave and phase boundary.
    \item {Region 3 (Sample):} Transformed martensite phase behind the phase boundary.
    \item {Region 1p (Plate):} Stress-free cooling plate.
    \item {Region 2p (Plate):} Compressed cooling plate.
\end{itemize}
Across the contact interface ($x=0$), the stress and velocity in regions 3 and 2p are the same because the sample and the cooling plate are in contact.
However, the two jump conditions (\ref{jump1}, \ref{jump2}) are insufficient to uniquely determine the strain and velocity in all regions, as the phase boundary speed appears as an additional unknown. It corresponds to the classical two-phase Riemann problem, where multiple admissible solutions can satisfy the same initial data and the mechanical balance laws. In contrast to single phase hyperbolic systems, where jump conditions (\ref{jump1}, \ref{jump2}) combined with entropy inequality using Lax criteria \cite{lax1973hyperbolic} ensure uniqueness, the presence of a moving phase boundary introduces an additional unknown. As a result, the problem exhibits non-uniqueness, with infinitely many weak solutions that all satisfy the jump conditions but differ in the speed of the phase boundary and strain and velocity in all regions. To resolve this, an additional condition termed as the kinetic relation is required to determine the phase boundary speed.

\subsubsection{Kinetic relation}
We use a kinetic relation proposed by Abeyaratne and Knowles \cite{abeyaratne_driving_1990,Abeyaratne_Knowles_2006} that is suitable for a burst-type transformation. This relation is consistent with the $2^{nd}$ law of thermodynamics (expressed by
the Clausius-Duhem inequality): it can be considered as the simplest relation between velocity and configurational force (i.e., driving traction).  The temperature at the 
sample/cooling plate interface is assumed to remain constant, as heat transfer due to conduction is negligible on a short timescale of wave propagation. The kinetic relation links the thermodynamic driving traction acting on the phase boundary to the entropy production rate, thereby quantifying the dissipative effects inherent to the transformation. The explicit expression for the driving traction $f$ is given by:
\begin{equation}
 f(\varepsilon^+,\varepsilon^-) = \Bigl([\![\varphi]\!]-\frac{1}{2}\bigl(\sigma^++\sigma^-\bigr)\bigl(\varepsilon^+-\varepsilon^-\bigr)\Bigr)\\
\end{equation}
\begin{figure}[h!]
  \centering
  \begin{subfigure}[b]{0.37\textwidth}
    \includegraphics[width=\linewidth]{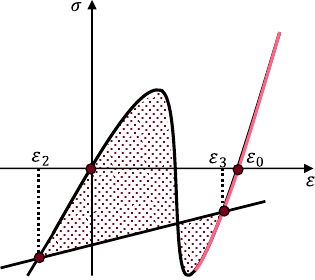}
    \caption{}
    \label{fig:kineticrelation_a}
  \end{subfigure}
  \hspace{5em}
  \begin{subfigure}[b]{0.43\textwidth}
    \includegraphics[width=\linewidth]{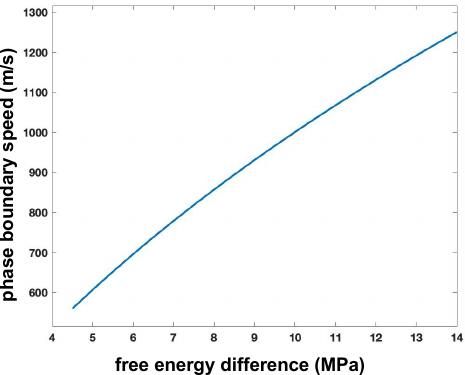}
    \caption{}
    \label{fig:kineticrelation_b}
  \end{subfigure}\\
  \caption{(\protect\subref{fig:kineticrelation_a}) Strain in each region illustrated on the stress strain curve, (\protect\subref{fig:kineticrelation_b}) phase boundary speed with respect to free energy difference.}
\end{figure}
 The term $[\![\varphi]\!] = \varphi^+ - \varphi^-$ represents the jump in free energy across the phase boundary (Figure \ref{fig:free_energycurve1}). The driving traction corresponds to the shaded area (Figure \ref{fig:kineticrelation_a}) between the stress-strain curve and the line that connects the strains of the two regions across the phase boundary. 
 The slope of the line connecting two regions is $\rho_0 s^2$ (equation \ref{jump2}). The second law of thermodynamics requires that the dissipation rate $D$ be non-negative, i.e., 
\begin{equation}\label{dissipation}
 D(\varepsilon^+,\varepsilon^-) = \Bigl([\![\varphi]\!]-\frac{1}{2}\bigl(\sigma^++\sigma^-\bigr)\bigl(\varepsilon^+-\varepsilon^-\bigr)\Bigr)s \geq 0.
\end{equation}
 
The inequality \ref{dissipation} provides a thermodynamic constraint, but is alone insufficient to uniquely determine the phase boundary speed. To resolve this, an additional kinetic relation is introduced, establishing functional dependence between the  velocity of the phase boundary and the local driving traction. We assume the linear relationship  $s = \mu f(\varepsilon^+,\varepsilon^-)$, where $\mu>0$ is the mobility \cite{abeyaratne_driving_1990}. This linear relationship ensures the satisfaction of the Clausius-Duhem inequality (\ref{dissipation}). Coupling this kinetic relation with the jump conditions (\ref{jump1} and \ref{jump2}) determines the phase boundary speed, as well as the strain and velocity fields in all regions.

 For our numerical study, we adopt a mobility value of $\mu = 25 \times 10^{-3}$ m/(s$\cdot$MPa). Figure \ref{fig:kineticrelation_b} illustrates that the phase boundary speed increases monotonically with the free energy difference. This observation suggests that a higher hysteresis, a characteristic of the burst transformation, corresponds to a higher phase boundary speed, consistent with our assertion
 of the origin of a burst transformation from austenite to martensite in this system.

\subsubsection{Fracture}
\begin{figure}[h!]
\centering
 \includegraphics[width=\linewidth]{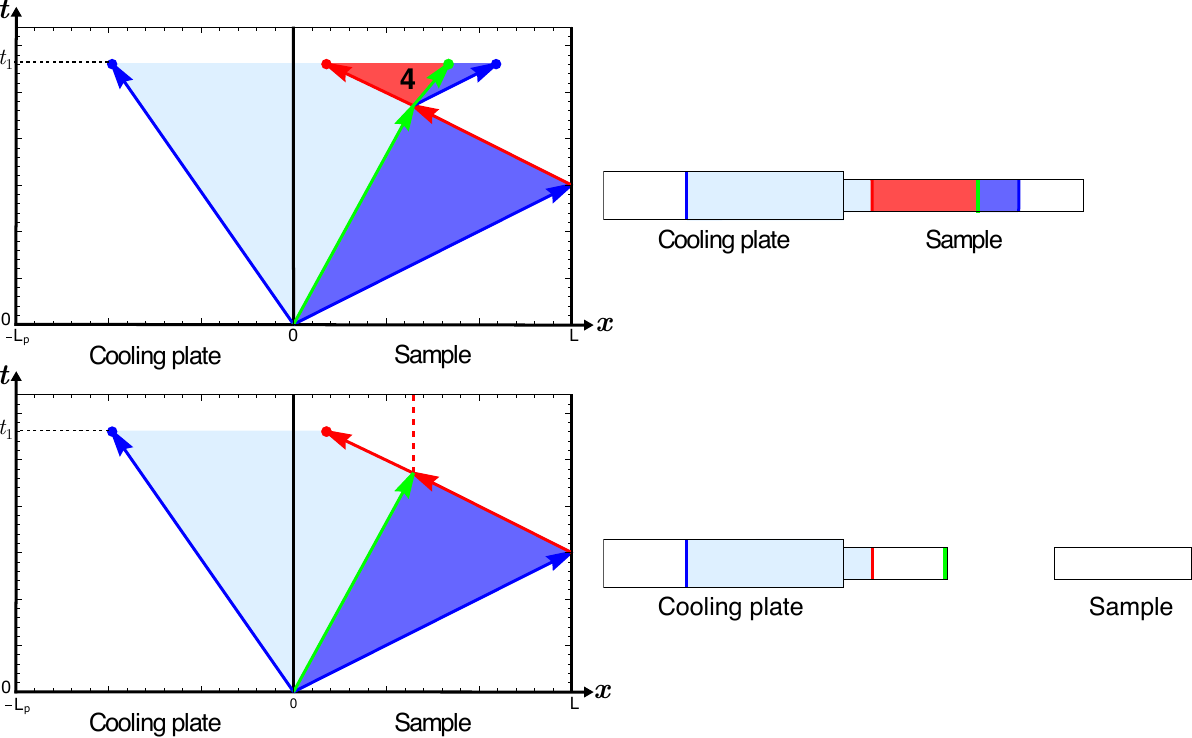}
 \caption{The $x-t$ diagram illustrating the tensile region (4) at the phase interface and the subsequent fracture at the phase interface, with a red dotted line indicating the point of fracture. The right
image is the corresponding Eulerian depiction at time `$t_1$' with fractured material flying away from the sample.}
    \label{condfrac}

\end{figure}

\begin{figure}[h!]
  \centering
  \begin{subfigure}[b]{0.42\textwidth}
    \includegraphics[width=\linewidth]{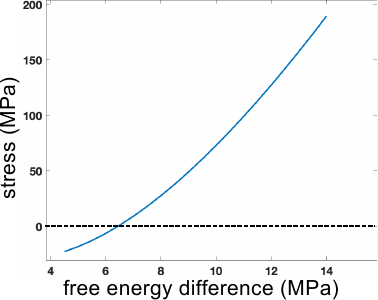}
    \caption{}
    \label{fig:condgraph_a}
  \end{subfigure}
  \hspace{5em}
  \begin{subfigure}[b]{0.42\textwidth}
    \includegraphics[width=\linewidth]{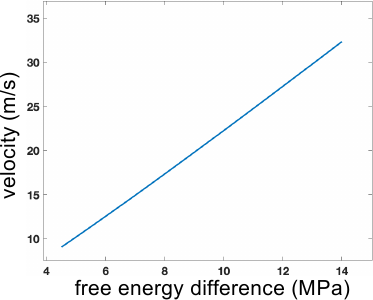}
    \caption{}
    \label{fig:condgraph_b}
  \end{subfigure}\\
  \caption{(\protect\subref{fig:condgraph_a}) Stress in region 4 vs. free energy difference, (\protect\subref{fig:condgraph_b}) Velocity of fractured material vs. free energy difference.}
\end{figure}

Continuing the $x-t$ diagram, the compressive wave reaches the free end of the sample ($x=$ L), where it reflects as a tensile wave and propagates back toward the phase boundary (Figure \ref{condfrac}). When this wave impacts the phase boundary, it can generate the tensile region within the martensite region (region 4) for a sufficiently  high free energy difference (Figure \ref{fig:condgraph_a}). The resulting tensile stress, if sufficiently large, can induce fracture at the phase boundary due to the pre-existing interfacial stress. Given the brittle nature of the zirconia sample, plastic deformation around the crack is minimal, leading to a propensity for sudden fracture. 

However, there may be cases where the fracture takes time (nucleation and crack growth). If fracture occurs at the phase boundary, the martensite portion has a positive linear momentum and will fly away from the sample. Figure \ref{fig:condgraph_b} shows the relationship between the free energy difference and the velocity of the fractured material, indicating that a higher energy barrier leads to significantly faster velocities of fractured specimens, providing a kinetic explanation for the explosive disintegration observed in experiments.
\subsubsection{Jumping}
\begin{figure}[h!]
\centering
 \includegraphics[width=\linewidth]{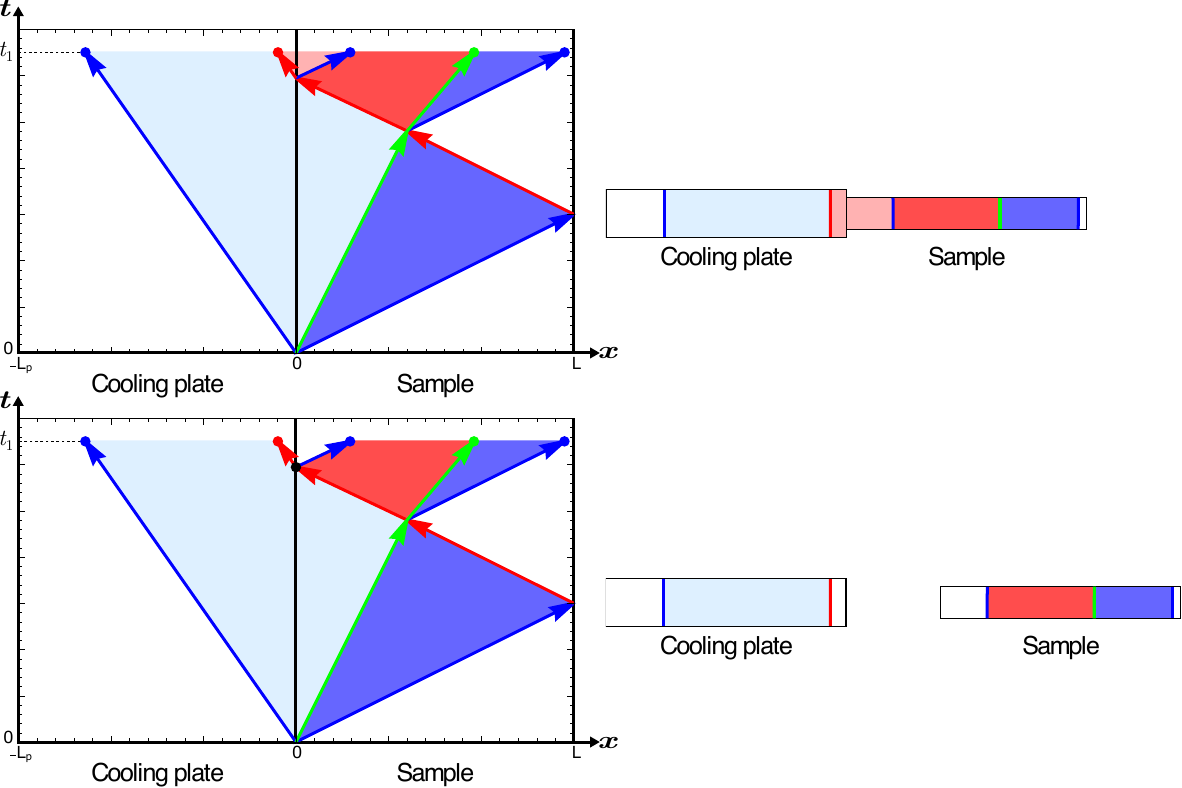}
 \caption{$x-t$ diagram showing the tensile region at the contact interface and jumping of sample with black dot at the sample cooling plate interface ($x = 0$) representing the time of separation. The right image is the corresponding Eulerian depiction at time ‘$t_1$’ with sample flying away from the cooling plate.}
    \label{cond_jump}
\end{figure}

\begin{figure}[h!]
  \centering
  \begin{subfigure}[b]{0.42\textwidth}
    \includegraphics[width=\linewidth]{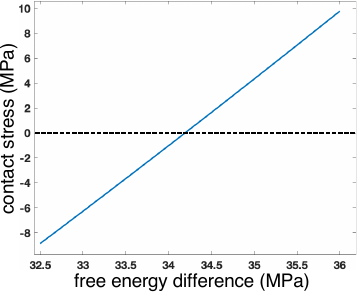}
    \caption{}
    \label{fig:condgraph2_a}
  \end{subfigure}
  \hspace{5em}
  \begin{subfigure}[b]{0.42\textwidth}
    \includegraphics[width=\linewidth]{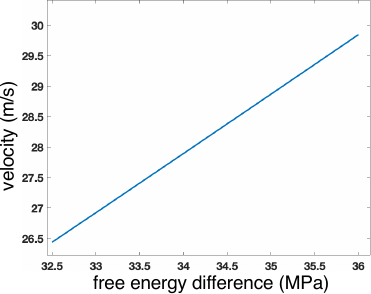}
    \caption{}
    \label{fig:condgraph2_b}
  \end{subfigure}\\
  \caption{(\protect\subref{fig:condgraph2_a}) Contact stress vs. free energy difference  shows that for high free energy difference the contact stress becomes tensile. (\protect\subref{fig:condgraph2_b}) Initial velocity of sample after jump vs. the  free energy difference.}
\end{figure}

Assuming that the fracture does not occur in region 4, continuing the $x-t$ diagram, the tensile wave continues to propagate through the martensitic phase and impacts the sample-cooling plate interface ($x=0$) (Figure \ref{cond_jump}). 
Upon impact, the interaction between the reflected wave (in the sample) and the transmitted wave (in the cooling plate) dictates the interfacial stress state. As shown in Figure \ref{fig:condgraph2_a}, a sufficiently high free energy difference generates a tensile stress at this interface.
Since two solids in contact cannot sustain tensile stress between them, it leads to separation, causing the sample to jump off the cooling plate due to the positive linear momentum of the sample (Figure \ref{fig:condgraph2_b}).

\begin{figure}[h!]
\centering
 \includegraphics[width=\linewidth]{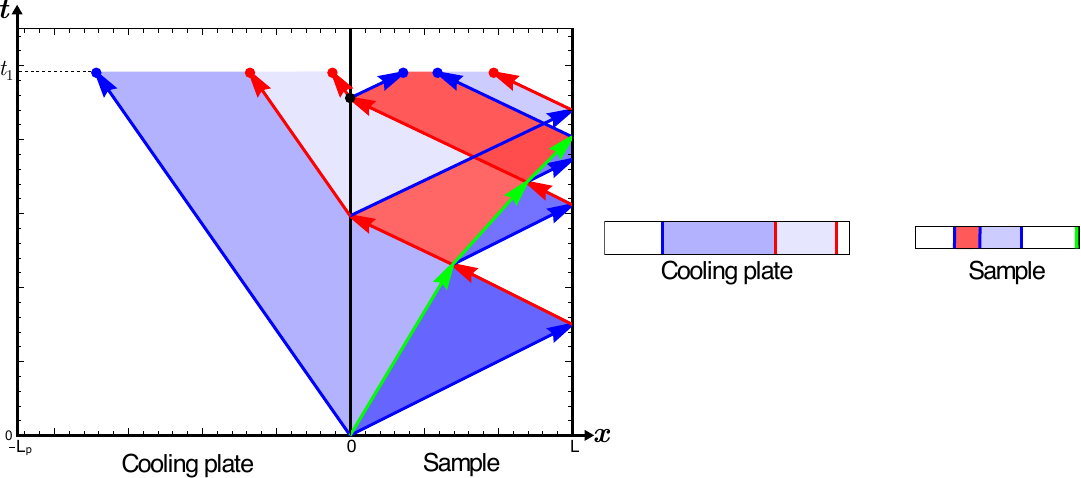}
 \caption{$x-t$ diagram showing jumping of the sample as the second wave interacting with sample cooling plate contact interface ($x = 0$) initiates the jump. The black dot at the sample cooling plate interface ($x = 0$) denotes the time of separation. The right
image is the corresponding Eulerian depiction at time ‘$t_1$’ with sample flying away from the cooling plate.}
    \label{condjump2}
\end{figure}

In scenarios characterized by a lower free energy difference, the arrival of the first wave at the contact interface may not produce the tensile stress required to initiate jumping, as illustrated in (Figure \ref{fig:condgraph2_a}). However, the second wave that impacts the contact interface can induce the conditions necessary for jumping, as shown in the Figure \ref{condjump2}.

 Furthermore, as the phase boundary speed decreases with
 a corresponding low free energy difference, the condition of jumping may instead be triggered by the third or subsequent waves.  
\subsubsection{Jumping due to cooling plate}
In regimes characterized by a small free energy difference, none of the waves propagating from the sample to the sample-cooling plate interface induce jumping. In such cases, the waves propagating within the cooling plate reflect from the free end ($x=-$L$_{p}$) as tensile wave.

\begin{figure}[h!] 
\centering
 \includegraphics[width=\linewidth]{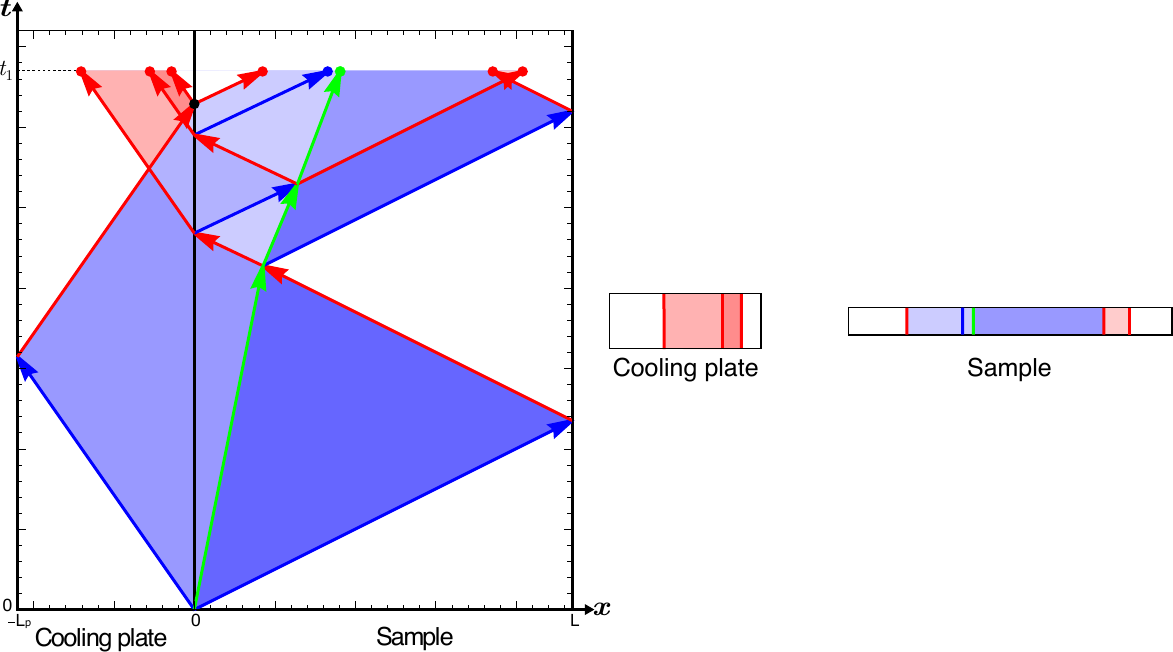}
 \caption{$x-t$ diagram showing the jump when the wave coming from cooling plate interacts with contact interface with black dot at the sample cooling plate interface ($x = 0$) showing the time of separation. The right
image is the corresponding Eulerian depiction at time ‘$t_1$’ with sample flying away from the cooling plate.}
    \label{condjump3}
\end{figure}

On the basis of the impedance mismatch of the sample and the cooling plate, the nature of transmitted and reflected waves remains the same as the initial wave. These tensile waves will always lead to a jump of the sample upon impacting the cooling plate sample interface, as shown in Figure \ref{condjump3}. To simplify the analysis, the thickness of the cooling plate is assumed to be sufficiently small to allow the reflected tensile wave from the free surface of the cooling plate to quickly reach the sample-cooling plate interface.

\subsection{Nucleation at top surface}
In this configuration, the transformation temperature is reached on the top surface, driven primarily by natural convection cooling. This results in martensite nucleation, with the phase boundary propagating downward from the top of the sample ($x=0$). 
\begin{figure}[h!]
     \centering
         \includegraphics[width=\linewidth]{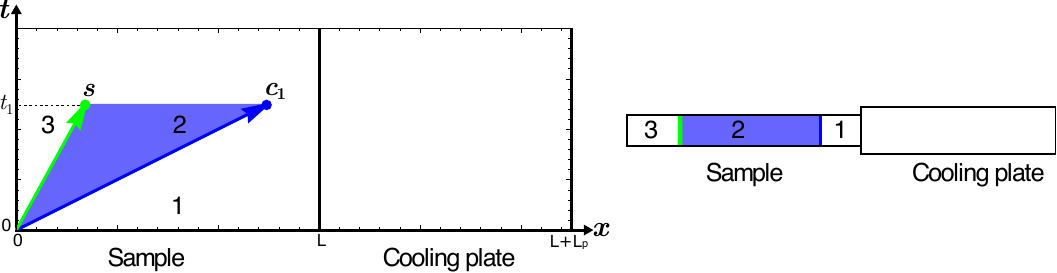}
        \caption{$x-t$ diagram showing the martensite nucleation at top of the sample and right image
is Eulerian version of $x-t$ diagram at time `$t_1$'. The wave speed in austenite and phase boundary speed are `$c_1$' and `$s$', respectively.}
         \label{conv1}
    \end{figure}
    Figure \ref{conv1} illustrates the $x-t$ diagram. Upon initiation, the compressive wave with elastic wave speed ($c_1$, blue line) travels toward the cooling plate, and the phase boundary propagates with speed ($s$, green line) trailing behind the compressive wave.

The diagram identifies three distinct regions:
\begin{itemize}
    \item {Region 1:} Stress-free austenite phase ahead of the elastic wave.
    \item {Region 2:} Compressed austenite situated between the elastic wave and the phase boundary.
    \item {Region 3:} Stress-free martensite phase behind the propagating interface.
\end{itemize}
\begin{figure}[h!]
  \centering
  \begin{subfigure}[b]{0.38\textwidth}
    \includegraphics[width=\linewidth]{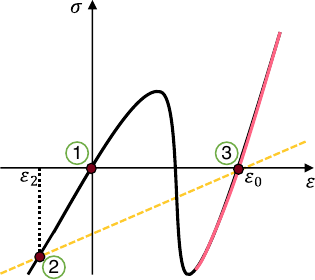}
    \caption{}
    \label{fig:stress strain_a}
  \end{subfigure}
  \hspace{5em}
  \begin{subfigure}[b]{0.43\textwidth}
    \includegraphics[width=\linewidth]{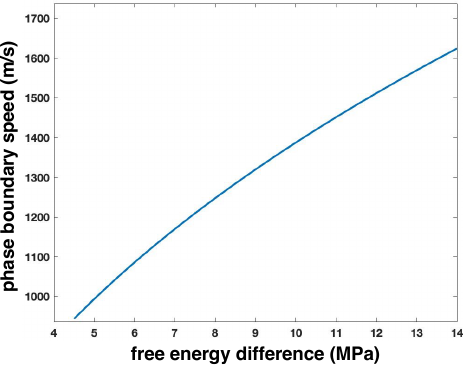}
    \caption{}
    \label{fig:stress strain_b}
  \end{subfigure}\\
 \caption{
(\protect\subref{fig:stress strain_a}) Stress-strain diagram illustrating the strain state in each region. The slope of the yellow line connecting the states across the phase boundary represents $\rho_0 s^2$.
(\protect\subref{fig:stress strain_b}) Phase boundary speed versus free energy difference.
}
\end{figure}
Figure \ref{fig:stress strain_a} shows the stress distribution in each region on the stress-strain curve. For the convective case, the phase boundary speed increases monotonically with the free energy difference (Figure \ref{fig:stress strain_b}).

 \subsubsection{Fracture}   
\begin{figure}[h!]
     \centering

         \includegraphics[width=0.9\linewidth]{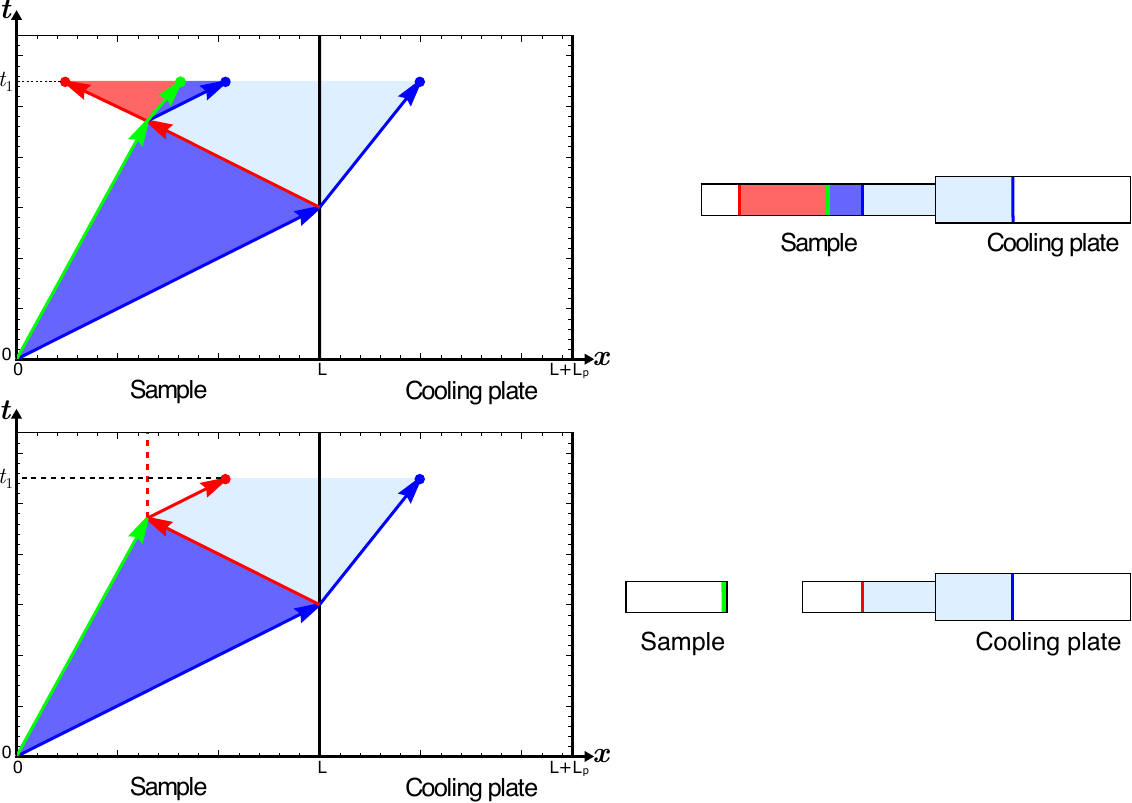}
        \caption{$x-t$ diagram showing the tensile region (red region) at the phase interface and the fracture at the phase interface with red dotted line showing the point of fracture. The right image is
the corresponding Eulerian depiction at time ‘$t_1$’ with fractured material flying away from the sample.}
         \label{convfrac}
    
\end{figure}

\begin{figure}[h!]
  \centering
  \begin{subfigure}[b]{0.42\textwidth}
    \includegraphics[width=\linewidth]{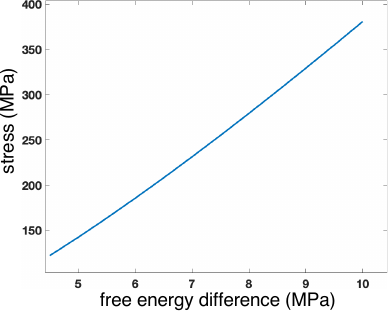}
    \caption{}
    \label{fig:convgraph_a}
  \end{subfigure}
  \hspace{5em}
  \begin{subfigure}[b]{0.42\textwidth}
    \includegraphics[width=\linewidth]{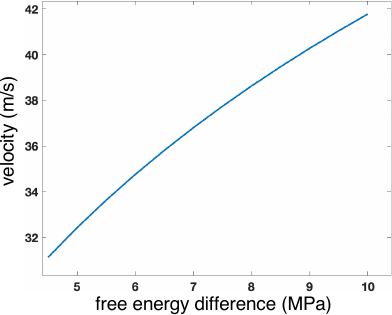}
    \caption{}
    \label{fig:convgraph_b}
  \end{subfigure}\\
  \caption{(\protect\subref{fig:convgraph_a}) tensile stress at the phase interface vs free energy difference, (\protect\subref{fig:convgraph_b}) fractured material velocity vs free energy difference.}
\end{figure}

Continuing the analysis of the $x-t$ diagram, the compressive wave reaches the sample cooling plate interface ($x=$L), the transmitted wave travels in the cooling plate, 
while the reflected tensile wave propagates toward the phase boundary (Figure \ref{convfrac}). 
Upon impacting the phase boundary, the reflected tensile wave generates tension in the martensite region, which can lead to fracture under high tensile stress (Figure \ref{fig:convgraph_a}). The fractured part (martensitic phase) will fly away from the sample due to its positive linear momentum (Figure \ref{fig:convgraph_b}).\\

\subsubsection{Jumping of the sample}
\begin{figure}[h]
     \centering

         \includegraphics[width=\linewidth]{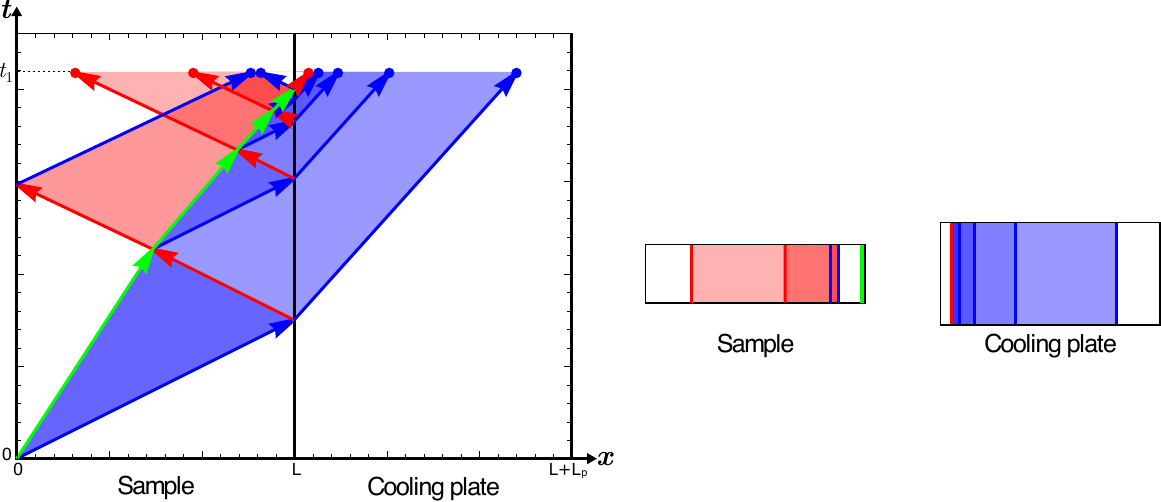}
        \caption{$x-t$ diagram showing the jump when the phase boundary (green) reaches the contact interface ($x=0$) depicting full transformation. The right
image is the corresponding Eulerian depiction at time ‘$t_1$’ with sample flying away from the cooling plate.}
         \label{convjump}
\end{figure}

\begin{figure}[h!]
  \centering
  \begin{subfigure}[b]{0.44\textwidth}
    \includegraphics[width=\linewidth]{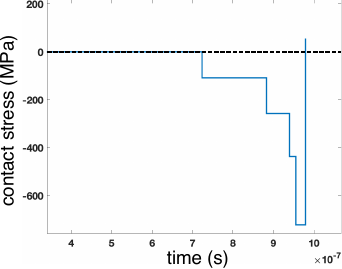}
    \caption{}
    \label{fig:convjump2_a}
  \end{subfigure}
  \hspace{5em}
  \begin{subfigure}[b]{0.43\textwidth}
    \includegraphics[width=\linewidth]{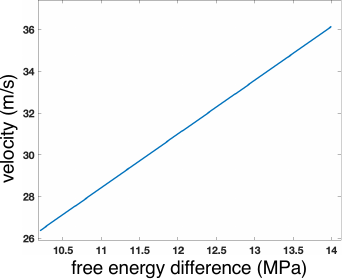}
    \caption{}
    \label{fig:convjump2_b}
  \end{subfigure}\\
  \caption{(\protect\subref{fig:convjump2_a}) variation of contact stress with time showing tensile stress when phase boundary reaches contact interface, (\protect\subref{fig:convjump2_b}) velocity of jump vs free energy difference.}
\end{figure}

Assuming that the fracture does not occur, and continuing the $x-t$ diagram, the sample/cooling plate interface remains in a state of compression until it completely transforms, as shown in the Figure (\ref{convjump}). The phase boundary impacts the sample cooling plate interface ($x=$L), acts as a tensile wave, initiating the jump. The sample jumps away from the cooling plate due to its positive linear momentum (Figure \ref{fig:convjump2_b}).

\subsubsection{Jumping due to cooling plate}
There can be the case that the width of the cooling plate is small enough such that the waves traveling within it, upon reflecting from its end, reach the cooling plate-sample interface before the sample fully transforms. The reflected wave, being a tensile wave, induces the jump.
\begin{figure}[h!]
\centering
 \includegraphics[width=0.95\linewidth]{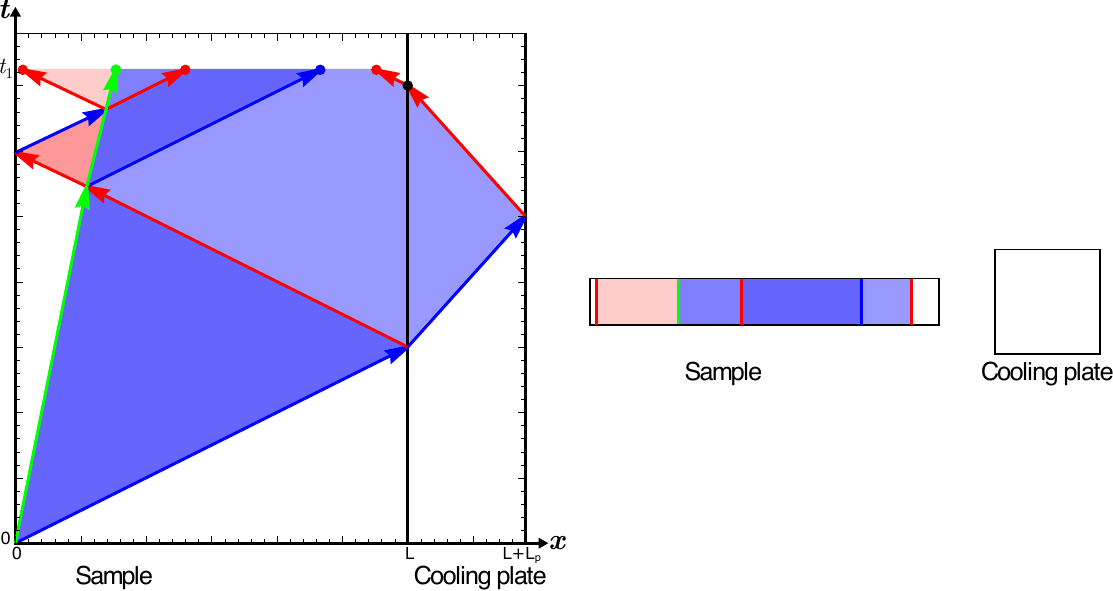}
 \caption{$x-t$ diagram showing the jump when tensile wave from cooling plate reaches the contact interface with black dot at the sample cooling plate interface ($x=L$) denotes the time of jump. The right
image is the corresponding Eulerian depiction at time ‘$t_1$’ with sample flying away from the cooling plate.}
    \label{convjump3}
\end{figure}
For simplification, the width of the cooling plate is taken very small compared to the width of the sample, ensuring that the wave from the cooling plate arrives first before the full transformation (Figure \ref{convjump3}).

\section{Conclusion}

This study provides a comprehensive investigation into the dynamics of burst phase transformation of the ceramic shape memory alloy $((\text{Zr}_{\psi}\text{Hf}_{1-\psi})\text{O}_2)_{0.775}((\text{Y}_{0.5}\text{Nb}_{0.5})\text{O}_2)_{0.225}$ under different nucleation conditions. Driven by a high transformation energy barrier, this burst-type phase transformation generates stress waves that propagate through both the alloy and the cooling plate. By systematically evaluating temperature-induced phase transformation for both the top-surface (dominated by convection) and bottom-surface in contact with the cooling plate nucleation modes (dominated by conduction), we applied $x-t$ diagrams, jump conditions, and kinetic relation of phase transformation to resolve the complex interplay between dynamic stress, particle velocity, and phase boundary speed during the transformation process.

Our analysis resolves the physical mechanism that governs transformation-induced fracture. High-amplitude tensile stresses are generated by rarefaction shock interacting with the moving phase boundary, superimposed onto pre-existing interfacial stress. When these local tensile stresses exceed the interfacial strength, fracture initiates at the phase boundary on microsecond timescales. While shape memory actuators are traditionally limited by heat transfer rates and operate slowly, these wave-driven fracture mechanisms enable ultra-fast energy release, offering strong potential for single-use explosive actuators and emergency safety valves.

Furthermore, the jumping phenomenon observed during burst transformations is demonstrated to be a direct consequence of rarefaction shock interaction with the sample cooling plate contact interface. Rarefaction shock can produce tensile stress at the unbonded sample–plate interface; because an unbonded solid interface cannot support tension, mechanical decoupling occurs and the sample jumps from the cooling plate due to positive linear momentum. By evaluating phase boundary speeds across both nucleation regimes using the kinetic relation, our framework directly links phase boundary velocity to the resulting jump dynamics observed experimentally in ceramic shape memory alloy. Integrating $x-t$ wave diagrams, driving mobility, and phase boundary kinetic relations successfully bridge the gap between fundamental phase boundary kinetics and macroscopic physical phenomena, allowing accurate predictions of fracture initiation points and jump behavior. 

Tailoring the acoustic impedance, geometry, and thermal contact properties of the cooling plate provides a clear engineering pathway to control and optimize the actuation response. Ultimately, because this framework relies on universal continuum jump conditions and kinetic constraints, it offers a generalized explanation for experimentally observed burst-induced jumping and fracture phenomena across diverse material systems, including Cu-Al-Fe-Mn, Ni-Fe-Ga-Co, Cu-Al-Ni, and Co-Ni-Ga metallic alloys, as well as organic molecular crystals.

\appendix
\numberwithin{figure}{section}
\section{Thermal analysis of the sample}\label{heat_analysis}

For temperature-induced transformation, the question arises: does martensite nucleation initiate at the bottom surface in contact with the cooling plate or at the upper surface exposed to the ambient atmosphere? Gu et al. \cite{Gu2018} have demonstrated that martensite nucleation in ceramic samples can occur at the upper region, far from the cooling interface. (see Fig. 2b \cite{Gu2018}). 

This observation serves as a compelling motivation to conduct a comprehensive analysis of transient heat transfer processes during the cooling of the shape memory alloy sample.\\

\textbf{\underline{Experimental and Numerical Setup:}}\\
 The experiment involves placing the sample on a temperature-controlled plate and heating the sample above the austenite finish temperature to ensure fully austenitic initial state. The temperature-controlled plate is then cooled at a rate of 10 K/min. The sample loses heat through conduction at the cooling plate interface alongside natural convection and radiation across surfaces exposed to ambient air. 
 \begin{figure}[h]
     \centering

         \includegraphics[width=0.7\linewidth]{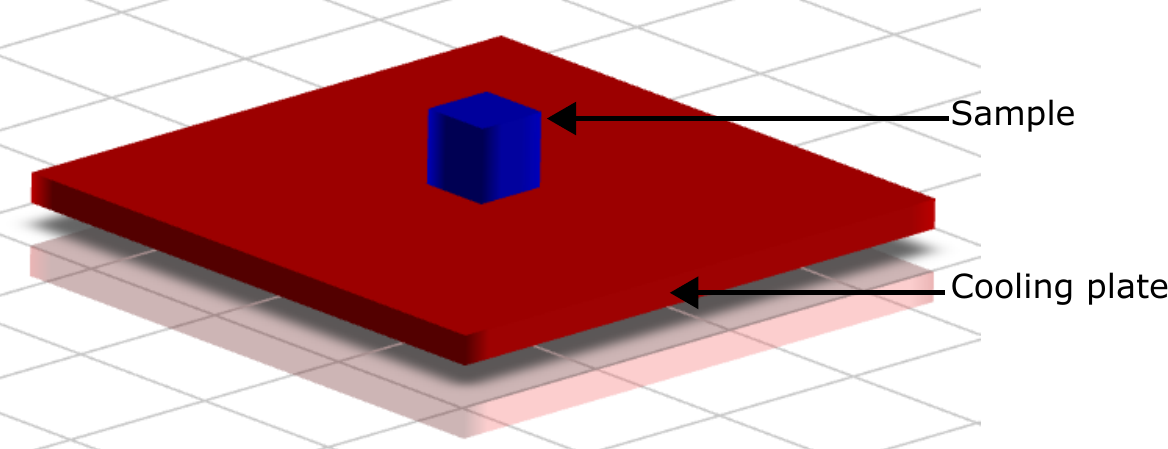}
        \caption{Experimental setup showing the sample (blue) positioned at the center of the cooling plate (red).}
         \label{setup}
\end{figure}
A 3D transient thermal simulation was done in ANSYS Fluent to simulate the spatio-temporal temperature field within the sample. The numerical domain comprises a cubic sample ($2.5 \times 2.5 \times 2.5\text{ mm}$) centrally positioned on a graphite plate ($20 \times 20 \times 1\text{ mm}$), with  assumption of solid-solid thermal contact specified at the interface\footnote{Typically, discrepancies between experimental and theoretical results may arise from imperfect plate–sample contact due to surface roughness.}. The initial sample and plate temperature is set to $T_0 = 973.15\ \mathrm{ K}$, placing the sample fully in the austenite phase. Transient cooling at $10\text{ K/min}$ is applied to the bottom surface of the graphite plate. The top and lateral surfaces of the sample, along with the exposed top surface of the plate, are subjected to combined natural convection and surface-to-ambient thermal radiation at an ambient temperature of $T_{\infty}=298.15\ \mathrm{ K}$.

\begin{figure}[h!]
  \centering
  \begin{subfigure}[b]{0.45\textwidth}
    \includegraphics[width=\linewidth]{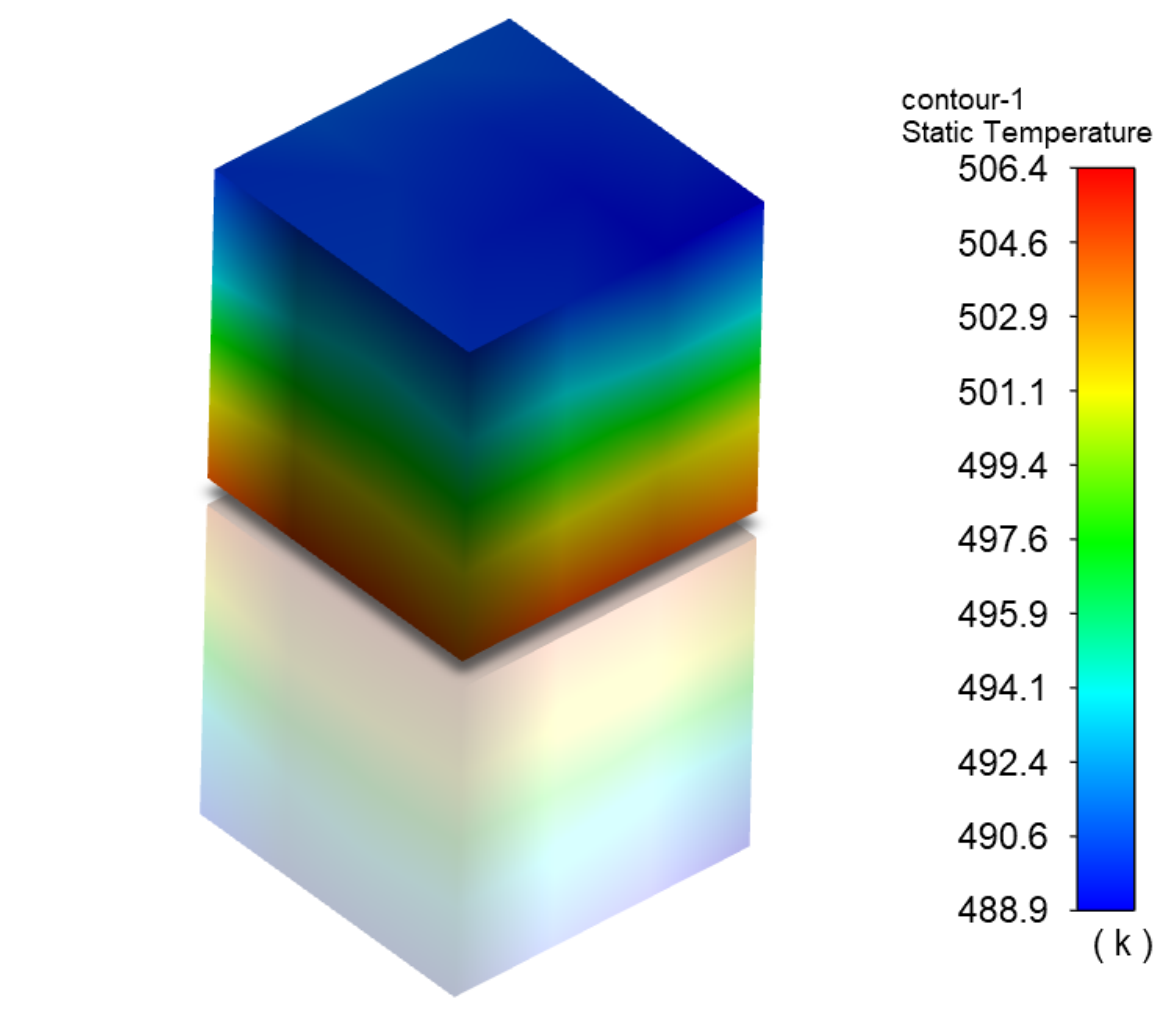}
    \caption{}
    \label{fig:ceramicheat_a}
  \end{subfigure}
  \hspace{2em}
  \begin{subfigure}[b]{0.45\textwidth}
    \includegraphics[width=\linewidth]{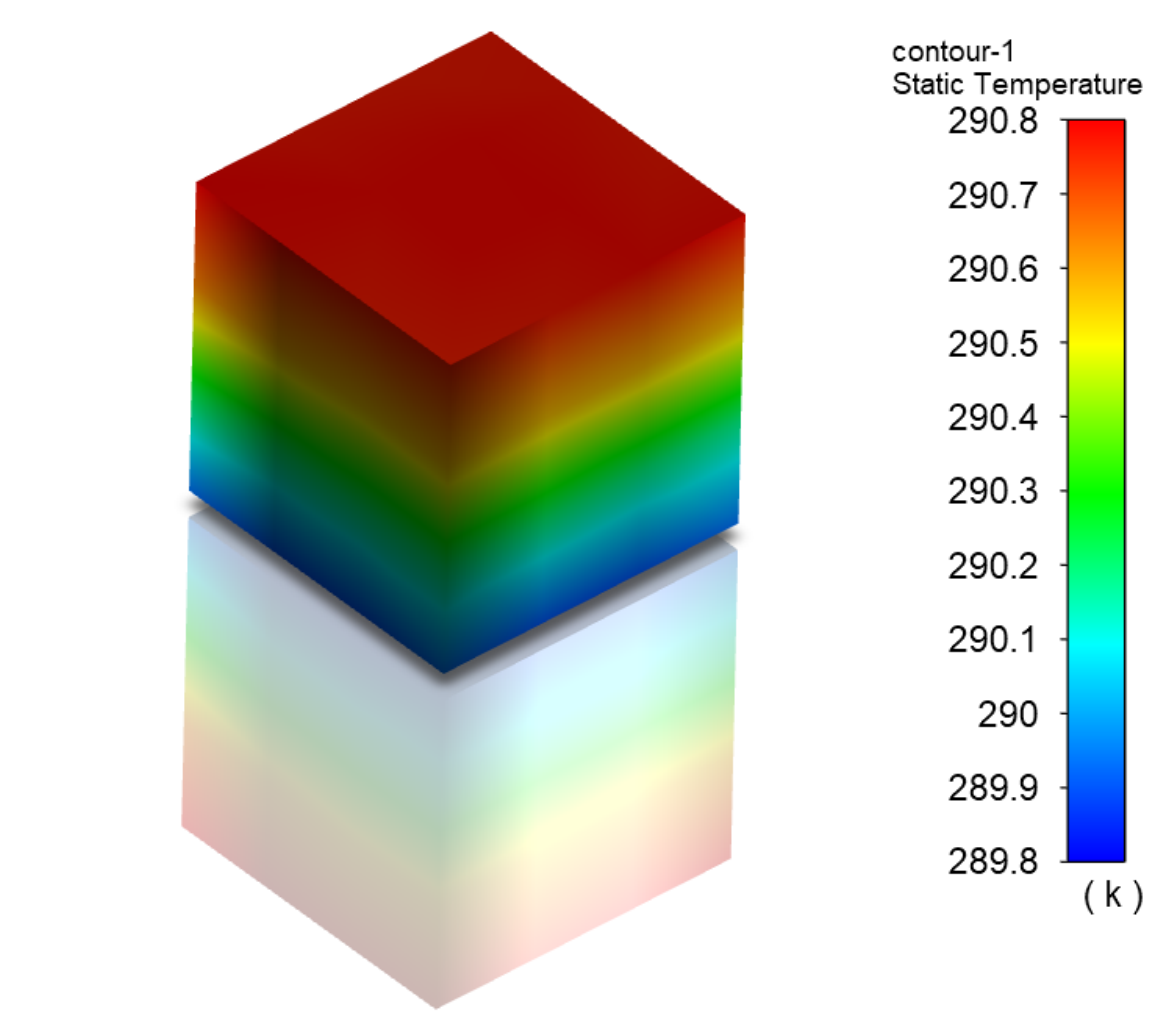}
    \caption{}
    \label{fig:ceramicheat_b}
  \end{subfigure}\\
  
  \caption{Temperature contours of a zirconia ceramic sample during cooling from an initial temperature of $973.15\ \mathrm{K}$: (\protect\subref{fig:ceramicheat_a}) the cooling plate temperature is $504\ \mathrm{K}$, with the lowest temperature at the top surface; and (\protect\subref{fig:ceramicheat_b}) the cooling plate temperature is $289\ \mathrm{K}$, with the lowest temperature at the bottom surface in contact with the cooling plate.}

  \label{heatmap}
\end{figure}
Figure \ref{setup} depicts the experimental setup, while Figure \ref{heatmap} presents the temperature contours at two distinct time instants corresponding to plate temperatures of $504\ \mathrm{K}$ and $289\ \mathrm{K}$. Ceramics exhibit low thermal diffusivity, $\alpha = 1.1 \times 10^{-5}$ to $2.2 \times 10^{-5}\ \mathrm{m^2/s}$, resulting in relatively slow conductive heat transport through the sample bulk compared with heat dissipation from the exposed surfaces. During the early stage of cooling, the high sample temperature enhances radiative heat loss ($\sim T^4$) and natural convection, causing the upper exposed surface to cool more rapidly than the interior and bottom surface. Consequently, at higher transformation temperatures, phase nucleation is expected to initiate at the top surface (Figure \ref{fig:ceramicheat_a}). As the sample temperature decreases, radiative and convective heat losses become less significant, and conduction to the cooling plate becomes the dominant heat-transfer mechanism. Thus, at lower transformation temperatures, phase nucleation is expected to initiate at the bottom interface in direct contact with the cooling plate (Figure \ref{fig:ceramicheat_b}).

Overall, the spatiotemporal temperature field within the sample is governed by the initial system temperature and the thermal contact condition at the cooling plate interface. The analysis indicates that the likely nucleation location depends on the transformation temperature, with higher transformation temperatures favoring nucleation at the top exposed surface and lower transformation temperatures favoring nucleation at the bottom interface in contact with the cooling plate.

\normalsize
\vspace{2mm}

\vspace{5mm}
\noindent {\bf CRediT authorship contribution statement}\\
 \textbf{Ankit Kumar}: Writing—original draft, Conceptualization, Formal analysis, Investigation, Methodology, Software, Validation,
Visualization, Writing—review and editing. \textbf{Justin Jetter}: Writing -- review \& editing, Investigation, Validation, Data curation.  \textbf{Ekhard Quant}: Writing -- review \& editing, Investigation, Validation, Data Curation.  \textbf{Richard D. James}:  Conceptualization, Formal analysis, Supervision, Investigation, Methodology, Project administration, Resources, Writing—
review and editing, Funding acquisition.

\vspace{5mm}
\noindent {\bf Declaration of competing interest}
The authors declare that they have no known competing financial
interests or personal relationships that could have appeared to influence
the work reported in this paper.

\vspace{5mm}
\noindent {\bf Funding statement}
The author(s) disclosed receipt of the following financial support for the research, authorship, and/or publication of this article: This work was supported by the Vannevar Bush Faculty Fellowship to Richard D. James [ONR Grant No. N00014-19-1-2623].  This work also
benefited from the Bio-Inspired Material Architectures for Deep Sea (BIMADS) [ONR MURI Grant N000142312754].

 \bibliography{references}

@article{gu_exploding_2021,
	title = {Exploding and weeping ceramics},
	volume = {599},
	copyright = {2021 The Author(s), under exclusive licence to Springer Nature Limited},
	issn = {1476-4687},
	url = {https://www.nature.com/articles/s41586-021-03975-5},
	doi = {10.1038/s41586-021-03975-5},
	language = {en},
	number = {7885},
	urldate = {2023-11-08},
	journal = {Nature},
	author = {Gu, Hanlin and Rohmer, Jascha and Jetter, Justin and Lotnyk, Andriy and Kienle, Lorenz and Quandt, Eckhard and James, Richard D.},
	month = nov,
	year = {2021},
	note = {Number: 7885
Publisher: Nature Publishing Group},
	pages = {416--420},
}

@article{abeyaratne_driving_1990,
	title = {On the driving traction acting on a surface of strain discontinuity in a continuum},
	volume = {38},
	issn = {0022-5096},
	url = {https://www.sciencedirect.com/science/article/pii/002250969090003M},
	doi = {10.1016/0022-5096(90)90003-M},
	number = {3},
	urldate = {2023-11-08},
	journal = {Journal of the Mechanics and Physics of Solids},
	author = {Abeyaratne, Rohan and Knowles, James K.},
	month = jan,
	year = {1990},
	pages = {345--360},
}

@article{james_propagation_1980,
	title = {The propagation of phase boundaries in elastic bars},
	volume = {73},
	issn = {1432-0673},
	url = {https://doi.org/10.1007/BF00258234},
	doi = {10.1007/BF00258234},
	language = {en},
	number = {2},
	urldate = {2023-11-08},
	journal = {Archive for Rational Mechanics and Analysis},
	author = {James, Richard D.},
	month = jun,
	year = {1980},
	pages = {125--158},
}

@article{lai_shape_2013,
	title = {Shape {memory} and {superelastic} {ceramics} at {small} {scales}},
	volume = {341},
	url = {https://www.science.org/doi/full/10.1126/science.1239745},
	doi = {10.1126/science.1239745},
	number = {6153},
	urldate = {2023-11-08},
	journal = {Science},
	author = {Lai, Alan and Du, Zehui and Gan, Chee Lip and Schuh, Christopher A.},
	month = sep,
	year = {2013},
	note = {Publisher: American Association for the Advancement of Science},
	pages = {1505--1508},
}

@article{nikolaev_burst_2014,
	title = {The burst character of thermoelastic shape-memory deformation in crystals of {Cu}-{Al}-{Ni} alloys},
	volume = {40},
	issn = {1063-7850, 1090-6533},
	url = {http://link.springer.com/10.1134/S1063785014020126},
	doi = {10.1134/S1063785014020126},
	language = {en},
	number = {2},
	urldate = {2023-12-13},
	journal = {Technical Physics Letters},
	author = {Nikolaev, V. I. and Yakushev, P. N. and Malygin, G. A. and Averkin, A. I. and Chikiryaka, A. V. and Pulnev, S. A.},
	month = feb,
	year = {2014},
	pages = {123--125},
}

@article{nikolaev_influence_2016,
	title = {Influence of partial shape memory deformation on the burst character of its recovery in heated {Ni}–{Fe}–{Ga}–{Co} alloy crystals},
	volume = {42},
	issn = {1090-6533},
	url = {https://doi.org/10.1134/S1063785016040209},
	doi = {10.1134/S1063785016040209},
	language = {en},
	number = {4},
	urldate = {2023-12-13},
	journal = {Technical Physics Letters},
	author = {Nikolaev, V. I. and Yakushev, P. N. and Malygin, G. A. and Averkin, A. I. and Pulnev, S. A. and Zograf, G. P. and Kustov, S. B. and Chumlyakov, Yu. I.},
	month = apr,
	year = {2016},
	pages = {399--402},
}

@article{nikolaev_burst_2010,
	title = {Burst character of thermoelastic shape memory deformation in ferromagnetic {Ni}-{Fe}-{Ga}-{Co} alloy},
	volume = {36},
	issn = {1090-6533},
	url = {https://doi.org/10.1134/S1063785010100123},
	doi = {10.1134/S1063785010100123},
	language = {en},
	number = {10},
	urldate = {2023-12-13},
	journal = {Technical Physics Letters},
	author = {Nikolaev, V. I. and Yakushev, P. N. and Malygin, G. A. and Pul’nev, S. A.},
	month = oct,
	year = {2010},
	pages = {914--917},
}

@article{yang_jumping_2016,
	title = {A jumping shape memory alloy under heat},
	volume = {6},
	copyright = {2016 The Author(s)},
	issn = {2045-2322},
	url = {https://www.nature.com/articles/srep21754},
	doi = {10.1038/srep21754},
	language = {en},
	number = {1},
	urldate = {2023-12-14},
	journal = {Scientific Reports},
	author = {Yang, Shuiyuan and Omori, Toshihiro and Wang, Cuiping and Liu, Yong and Nagasako, Makoto and Ruan, Jingjing and Kainuma, Ryosuke and Ishida, Kiyohito and Liu, Xingjun},
	month = feb,
	year = {2016},
	note = {Number: 1
Publisher: Nature Publishing Group},
	pages = {21754},
}

@article{nikolaev_burst-like_2020,
	title = {Burst-like shape recovery and caloric effects in {Ni}–{Fe}–{Ga}–{Co} single crystalline shape memory alloys},
	volume = {119},
	issn = {0966-9795},
	url = {https://www.sciencedirect.com/science/article/pii/S0966979519311173},
	doi = {10.1016/j.intermet.2020.106709},
	urldate = {2023-12-14},
	journal = {Intermetallics},
	author = {Nikolaev, V. I. and Stepanov, S. I. and Yakushev, P. N. and Krymov, V. M. and Kustov, S. B.},
	month = apr,
	year = {2020},
	pages = {106709},
}

@article{tong_photomechanical_2020,
	title = {Photomechanical molecular crystals and nanowire assemblies based on the [2+2] photodimerization of a phenylbutadiene derivative},
	volume = {8},
	issn = {2050-7534},
	url = {https://pubs.rsc.org/en/content/articlelanding/2020/tc/c9tc06946a},
	doi = {10.1039/C9TC06946A},
	language = {en},
	number = {15},
	urldate = {2023-12-14},
	journal = {Journal of Materials Chemistry C},
	author = {Tong, Fei and Xu, Wenwen and Guo, Tianyi and Lui, Brandon F. and Hayward, Ryan C. and Palffy-Muhoray, Peter and Al-Kaysi, Rabih O. and Bardeen, Christopher J.},
	month = apr,
	year = {2020},
	note = {Publisher: The Royal Society of Chemistry},
	pages = {5036--5044},
}

@article{naumov_mechanically_2015,
	title = {Mechanically {Responsive} {Molecular} {Crystals}},
	volume = {115},
	issn = {0009-2665},
	url = {https://doi.org/10.1021/acs.chemrev.5b00398},
	doi = {10.1021/acs.chemrev.5b00398},
	number = {22},
	urldate = {2023-12-14},
	journal = {Chemical Reviews},
	author = {Naumov, Panče and Chizhik, Stanislav and Panda, Manas K. and Nath, Naba K. and Boldyreva, Elena},
	month = nov,
	year = {2015},
	note = {Publisher: American Chemical Society},
	pages = {12440--12490},
}

@article{yadava_extraordinary_2020,
	title = {Extraordinary anisotropic thermal expansion in photosalient crystals},
	volume = {7},
	doi = {10.1107/S2052252519014581},
	journal = {IUCrJ},
	author = {Yadava, Khushboo and Gallo, Gianpiero and Bette, Sebastian and Mulijanto, Caroline and Karothu, Durga Prasad and Park, In-Hyeok and Medishetty, Raghavender and Naumov, Pance and Dinnebier, Robert and Vittal, Jagadese},
	month = jan,
	year = {2020},
}

@article{machlin_burst_1951,
	title = {Burst {Phenomenon} in the {Martensitic} {Transformation}},
	volume = {3},
	issn = {1543-1851},
	url = {https://doi.org/10.1007/BF03397387},
	doi = {10.1007/BF03397387},
	language = {en},
	number = {9},
	urldate = {2023-12-14},
	journal = {JOM},
	author = {Machlin, E. S. and Cohen, Morris},
	month = sep,
	year = {1951},
	pages = {746--754},
}

@inproceedings{harikrishnan_characteristic_2009,
	address = {Prague, Czech Republic},
	title = {Characteristic of {Burst} {Transformations} in {Pseudoelasticity} and {Shape} {Memory} {Effect}- a {Review}},
	url = {http://www.esomat.org/10.1051/esomat/200902019},
	doi = {10.1051/esomat/200902019},
	language = {en},
	urldate = {2023-12-14},
	booktitle = {{ESOMAT} 2009 - 8th {European} {Symposium} on {Martensitic} {Transformations}},
	publisher = {EDP Sciences},
	author = {Harikrishnan, K. and Misra, P. S. and Chandra, K. and Agarwala, Vinod S.},
	year = {2009},
	pages = {02019},
}

@article{guzilova_burst-like_2020,
	title = {Burst-like shape memory recovery and calorimetric effect in {Cu}-{Al}-{Ni} alloy single crystals at cyclic test},
	url = {https://mpm.spbstu.ru/article/2020.79.4/},
	doi = {10.18149/MPM.4612020_4},
	language = {en},
	urldate = {2023-12-14},
        journal = {Mechanics and Physics of Materials},
	author = {Guzilova, L.I. and Nikolaev, V.I. and Yakushev, P.N. and Stepanov, S.I. and Timashov, R.B. and Chikiryaka, A.V. and Pulnev, S.A.},
	year = {2020},
	note = {Publisher: Peter the Great St. Petersburg Polytechnic University},
}

@article{kustov_crossover_2023,
	title = {Crossover from mechanical stabilization of martensite to spanning avalanche-type reverse transformation of deformed {Cu}-{Al}-{Ni} shape memory crystals},
	volume = {948},
	issn = {0925-8388},
	url = {https://www.sciencedirect.com/science/article/pii/S092583882301054X},
	doi = {10.1016/j.jallcom.2023.169751},
	urldate = {2023-12-14},
	journal = {Journal of Alloys and Compounds},
	author = {Kustov, S. and Nikolaev, V. I. and Timashov, R. B. and Kustov, B. and Sapozhnikov, K. and Pulnev, S. A. and Yakushev, P. N. and Masdeu, F. and Wang, X. and Van Humbeeck, J.},
	month = jul,
	year = {2023},
	pages = {169751},
}

@article{zhao_elastic_2011,
	title = {Elastic properties of cubic, tetragonal and monoclinic {ZrO2} from first-principles calculations},
	volume = {415},
	issn = {0022-3115},
	url = {https://www.sciencedirect.com/science/article/pii/S0022311511004648},
	doi = {10.1016/j.jnucmat.2011.05.016},
	number = {1},
	urldate = {2023-12-14},
	journal = {Journal of Nuclear Materials},
	author = {Zhao, Xu-Shan and Shang, Shun-Li and Liu, Zi-Kui and Shen, Jian-Yun},
	month = aug,
	year = {2011},
	pages = {13--17},
}

@article{escobar_pressure-shear_1993,
	title = {On pressure-shear plate impact for studying the kinetics of stress-induced phase transformations},
	volume = {170},
	issn = {0921-5093},
	url = {https://www.sciencedirect.com/science/article/pii/092150939390375O},
	doi = {10.1016/0921-5093(93)90375-O},
	number = {1},
	urldate = {2024-06-25},
	journal = {Materials Science and Engineering: A},
	author = {Escobar, J. C. and Clifton, R. J.},
	month = oct,
	year = {1993},
	pages = {125--142},
}

@article{abeyaratne_kinetics_1997,
	title = {On the kinetics of an austenite → martensite phase transformation induced by impact in a {Cu}-{Al}-{Ni} shape-memory alloy},
	volume = {45},
	issn = {1359-6454},
	url = {https://www.sciencedirect.com/science/article/pii/S1359645496002765},
	doi = {10.1016/S1359-6454(96)00276-5},
	number = {4},
	urldate = {2024-06-25},
	journal = {Acta Materialia},
	author = {Abeyaratne, Rohan and Knowles, James K.},
	month = apr,
	year = {1997},
	pages = {1671--1683},
}

@article{abeyaratne_dynamics_1994,
	title = {Dynamics of propagating phase boundaries: adiabatic theory for thermoelastic solids},
	volume = {79},
	issn = {0167-2789},
	shorttitle = {Dynamics of propagating phase boundaries},
	url = {https://www.sciencedirect.com/science/article/pii/S0167278905800089},
	doi = {10.1016/S0167-2789(05)80008-9},
	number = {2},
	urldate = {2024-06-27},
	journal = {Physica D: Nonlinear Phenomena},
	author = {Abeyaratne, Rohan and Knowles, James K.},
	month = dec,
	year = {1994},
	pages = {269--288},
}

@article{abeyaratne_dynamics_1994-1,
	title = {Dynamics of propagating phase boundaries: {Thermoelastic} solids with heat conduction},
	volume = {126},
	issn = {1432-0673},
	shorttitle = {Dynamics of propagating phase boundaries},
	url = {https://doi.org/10.1007/BF00375642},
	doi = {10.1007/BF00375642},
	language = {en},
	number = {3},
	urldate = {2024-06-27},
	journal = {Archive for Rational Mechanics and Analysis},
	author = {Abeyaratne, Rohan and Knowles, James K.},
	month = sep,
	year = {1994},
	pages = {203--230},
}

@article{picornell_burst-like_2020,
	title = {Burst-like reverse martensitic transformation during heating, cooling and under isothermal conditions in stabilized {Ni}-{Ti}-{Nb}},
	volume = {180},
	issn = {1359-6462},
	url = {https://www.sciencedirect.com/science/article/pii/S1359646220300348},
	doi = {10.1016/j.scriptamat.2020.01.018},
	urldate = {2024-07-09},
	journal = {Scripta Materialia},
	author = {Picornell, C. and Pons, J. and Paulsen, A. and Frenzel, J. and Kaminskii, V. and Sapozhnikov, K. and Van Humbeeck, J. and Kustov, S.},
	month = apr,
	year = {2020},
	pages = {23--28},
}

@article{chluba_ultralow-fatigue_2015,
	title = {Ultralow-fatigue shape memory alloy films},
	volume = {348},
	url = {https://www.science.org/doi/full/10.1126/science.1261164},
	doi = {10.1126/science.1261164},
	number = {6238},
	urldate = {2024-11-20},
	journal = {Science},
	author = {Chluba, Christoph and Ge, Wenwei and Lima de Miranda, Rodrigo and Strobel, Julian and Kienle, Lorenz and Quandt, Eckhard and Wuttig, Manfred},
	month = may,
	year = {2015},
	note = {Publisher: American Association for the Advancement of Science},
	pages = {1004--1007},
}

@article{cui_combinatorial_2006,
	title = {Combinatorial search of thermoelastic shape-memory alloys with extremely small hysteresis width},
	volume = {5},
	copyright = {2006 Springer Nature Limited},
	issn = {1476-4660},
	url = {https://www.nature.com/articles/nmat1593},
	doi = {10.1038/nmat1593},
	language = {en},
	number = {4},
	urldate = {2024-11-20},
	journal = {Nature Materials},
	author = {Cui, Jun and Chu, Yong S. and Famodu, Olugbenga O. and Furuya, Yasubumi and Hattrick-Simpers, Jae and James, Richard D. and Ludwig, Alfred and Thienhaus, Sigurd and Wuttig, Manfred and Zhang, Zhiyong and Takeuchi, Ichiro},
	month = apr,
	year = {2006},
	note = {Publisher: Nature Publishing Group},
	pages = {286--290},
}

@article{ni_exceptional_2016,
	title = {Exceptional {Resilience} of {Small}-{Scale} {Au30Cu25Zn45} under {Cyclic} {Stress}-{Induced} {Phase} {Transformation}},
	volume = {16},
	issn = {1530-6984},
	url = {https://doi.org/10.1021/acs.nanolett.6b03555},
	doi = {10.1021/acs.nanolett.6b03555},
	number = {12},
	urldate = {2024-11-20},
	journal = {Nano Letters},
	author = {Ni, Xiaoyue and Greer, Julia R. and Bhattacharya, Kaushik and James, Richard D. and Chen, Xian},
	month = dec,
	year = {2016},
	note = {Publisher: American Chemical Society},
	pages = {7621--7625},
}

@article{zarnetta_identification_2010,
	title = {Identification of {Quaternary} {Shape} {Memory} {Alloys} with {Near}-{Zero} {Thermal} {Hysteresis} and {Unprecedented} {Functional} {Stability}},
	volume = {20},
	copyright = {Copyright © 2010 WILEY-VCH Verlag GmbH \& Co. KGaA, Weinheim},
	issn = {1616-3028},
	url = {https://onlinelibrary.wiley.com/doi/abs/10.1002/adfm.200902336},
	doi = {10.1002/adfm.200902336},
	language = {en},
	number = {12},
	urldate = {2024-11-20},
	journal = {Advanced Functional Materials},
	author = {Zarnetta, Robert and Takahashi, Ryota and Young, Marcus L. and Savan, Alan and Furuya, Yasubumi and Thienhaus, Sigurd and Maaß, Burkhard and Rahim, Mustafa and Frenzel, Jan and Brunken, Hayo and Chu, Yong S. and Srivastava, Vijay and James, Richard D. and Takeuchi, Ichiro and Eggeler, Gunther and Ludwig, Alfred},
	year = {2010},
	note = {\_eprint: https://onlinelibrary.wiley.com/doi/pdf/10.1002/adfm.200902336},
	pages = {1917--1923},
}

@article{picornell_stabilisation_2001,
	title = {Stabilisation of martensite by applying compressive stress in {Cu}-{Al}-{Ni} single crystals},
	volume = {49},
	issn = {1359-6454},
	url = {https://www.sciencedirect.com/science/article/pii/S1359645401003081},
	doi = {10.1016/S1359-6454(01)00308-1},
	number = {20},
	urldate = {2024-11-20},
	journal = {Acta Materialia},
	author = {Picornell, C and Pons, J and Cesari, E},
	month = dec,
	year = {2001},
	pages = {4221--4230},
}

@book{lax1973hyperbolic,
  title={Hyperbolic systems of conservation laws and the mathematical theory of shock waves},
  author={Lax, Peter D},
  year={1973},
  publisher={SIAM}
}

@article{ericksen1975equilibrium,
  title={Equilibrium of bars},
  author={Ericksen, Jerald L},
  journal={Journal of elasticity},
  volume={5},
  number={3},
  pages={191--201},
  year={1975},
  publisher={Springer}
}

@article{hopf_viscosity,
author = {Hopf, Eberhard},
title = {The partial differential equation $u_t + uu_x = \mu_{xx}$},
journal = {Communications on Pure and Applied Mathematics},
volume = {3},
number = {3},
pages = {201-230},
doi = {https://doi.org/10.1002/cpa.3160030302},
url = {https://onlinelibrary.wiley.com/doi/abs/10.1002/cpa.3160030302},
eprint = {https://onlinelibrary.wiley.com/doi/pdf/10.1002/cpa.3160030302},
year = {1950}
}

@article{malygin2019,
  title={Interfacial stresses and anomalous shape of pseudoelastic deformation curves in {Ni}$_{49}${Fe}$_{18}${Ga}$_{27}${Co}$_{6}$ alloy crystals compressed along the {[011]}$_{A}$ Axis},
  author={Malygin, Gennadii Alekseevich and Nikolaev, Vladimir Ivanovich and Krymov, Vladimir Mikailovich and Pul’nev, Sergei Appolonovich and Stepanov, Sergei Igorevich},
  journal={Technical Physics},
  volume={64},
  number={6},
  pages={819--827},
  year={2019},
  publisher={Springer}
}

@article{mohd_jani_review_2014,
	title = {A review of shape memory alloy research, applications and opportunities},
	volume = {56},
	issn = {0261-3069},
	url = {https://www.sciencedirect.com/science/article/pii/S0261306913011345},
	doi = {10.1016/j.matdes.2013.11.084},
	urldate = {2025-01-20},
	journal = {Materials \& Design (1980-2015)},
	author = {Mohd Jani, Jaronie and Leary, Martin and Subic, Aleksandar and Gibson, Mark A.},
	month = apr,
	year = {2014},
	pages = {1078--1113},
}

@article{abeyaratne_kinetic_1991,
	title = {Kinetic relations and the propagation of phase boundaries in solids},
	volume = {114},
	issn = {1432-0673},
	url = {https://doi.org/10.1007/BF00375400},
	doi = {10.1007/BF00375400},
	language = {en},
	number = {2},
	urldate = {2025-01-20},
	journal = {Archive for Rational Mechanics and Analysis},
	author = {Abeyaratne, Rohan and Knowles, James K.},
	month = jun,
	year = {1991},
	pages = {119--154},
}

@book{Abeyaratne_Knowles_2006, 
place={Cambridge}, 
title={Evolution of Phase Transitions: A Continuum Theory}, publisher={Cambridge University Press}, 
author={Abeyaratne, Rohan and Knowles, James K.}, 
year={2006}
}

@article{nikolaev_jumping_2021,
	title = {Jumping at strain recovery in shape memory {Cu}-{Al}-{Ni} single crystals},
	url = {https://mpm.spbstu.ru/article/2021.80.6/},
	doi = {10.18149/MPM.4712021_6},
	language = {en},
	urldate = {2025-03-11},
        journal = {Mechanics and Physics of Materials},
	author = {Nikolaev, V.I. and Timashov, R.B. and Pulnev, S.A. and Guzilova, L.I. and Butenko, P.N. and Stepanov, S.I.},
	year = {2021},
	note = {Publisher: Peter the Great St. Petersburg Polytechnic University},
}

@article{niemczura_dynamics_2006,
	title = {Dynamics of propagating phase boundaries in {NiTi}},
	volume = {54},
	issn = {0022-5096},
	url = {https://www.sciencedirect.com/science/article/pii/S0022509606000603},
	doi = {10.1016/j.jmps.2006.04.003},
	number = {10},
	urldate = {2025-05-17},
	journal = {Journal of the Mechanics and Physics of Solids},
	author = {Niemczura, J. and Ravi-Chandar, K.},
	month = oct,
	year = {2006},
	pages = {2136--2161},
}

@article{escobar_stress-wave-induced_2000,
	title = {Stress-wave-induced martensitic phase transformations in {NiTi}},
	volume = {505},
	issn = {0094-243X},
	url = {https://doi.org/10.1063/1.1303470},
	doi = {10.1063/1.1303470},
	number = {1},
	urldate = {2025-05-20},
	journal = {AIP Conference Proceedings},
	author = {Escobar, J. C. and Clifton, R. J. and Yang, S.-Y.},
	month = apr,
	year = {2000},
	pages = {267--270},
}

@article{Gu2018,
title = {Phase engineering and supercompatibility of shape memory alloys},
journal = {Materials Today},
volume = {21},
number = {3},
pages = {265-277},
year = {2018},
issn = {1369-7021},
doi = {https://doi.org/10.1016/j.mattod.2017.10.002},
url = {https://www.sciencedirect.com/science/article/pii/S1369702117305497},
author = {Hanlin Gu and Lars Bumke and Christoph Chluba and Eckhard Quandt and Richard D. James}
}

\end{document}